\documentclass{article}
\usepackage[T1,OT1]{fontenc}
\usepackage{microtype}
\usepackage{booktabs}
\usepackage{multirow}
\usepackage{makecell}
\usepackage[hyperfootnotes=false]{hyperref}

\usepackage[preprint]{icml2027}
\hypersetup{
  pdfauthor={Sanxin Jiang, Jiro Katto, Heming Sun},
  pdfsubject={Preprint on generative quantization for ultra-low-rate image compression}
}
\usepackage{amsmath,amssymb,mathtools,amsthm}
\usepackage{pgfplots,pgfplotstable}
\pgfplotsset{compat=1.18}
\usepackage[capitalize,noabbrev]{cleveref}
\theoremstyle{plain}
\newtheorem{proposition}{Proposition}[section]
\crefname{proposition}{Proposition}{Propositions}
\Crefname{proposition}{Proposition}{Propositions}
\crefname{algorithm}{Algorithm}{Algorithms}
\Crefname{algorithm}{Algorithm}{Algorithms}
\newcommand{\E}{\mathbb E}
\newcommand{\DG}{D_{\mathrm G}}
\newcommand{\DV}{D_{\mathrm{VQ}}}
\newcommand{\CB}{\mathcal C}
\definecolor{rdBlue}{HTML}{005F9E}
\definecolor{rdGreen}{HTML}{008065}
\definecolor{rdOrange}{HTML}{C9500B}
\icmltitlerunning{Generative Entropy-Constrained Vector Quantization}

\newcommand{\preprintauthor}[3]{%
  \begin{minipage}[t]{0.327\textwidth}
    \centering
    {\large\bfseries #1\par}
    \vspace{3pt}
    \small
    \parbox[t][4\baselineskip][t]{\linewidth}{\centering #2\par}\par
    \vspace{3pt}
    {\fontencoding{T1}\ttfamily\href{mailto:#3}{#3}\par}
  \end{minipage}%
}
\makeatletter
\newcommand{\preprintnotice}{%
  \global\icml@noticeprintedtrue
  \begingroup
    \let\thefootnote\relax
    \footnotetext{\hspace*{-\footnotesep}\textsuperscript{*}Corresponding author.\quad\Notice@String}%
  \endgroup
}
\makeatother

\begin{document}
\twocolumn[
\icmltitle{G-ECVQ: Generative Entropy-Constrained Vector Quantization\texorpdfstring{\\}{ }for Ultra-Low-Rate Image Compression}
\noindent
\preprintauthor{Sanxin Jiang\textsuperscript{*}}
  {Faculty of Artificial Intelligence\\
   Shanghai University of Electric Power\\
   Shanghai, China}
  {samjoe\_2018@shiep.edu.cn}\hfill
\preprintauthor{Jiro Katto}
  {Department of Computer Science\\
   and Communication Engineering\\
   Waseda University\\
   Tokyo, Japan}
  {katto@waseda.jp}\hfill
\preprintauthor{Heming Sun}
  {Faculty of Engineering\\
   Institute of Science Tokyo\\
   Tokyo, Japan}
  {son.k.2b4a@m.isct.ac.jp}\par
\icmlkeywords{Generative compression, vector quantization, entropy modeling, discrete optimization, diffusion models}
\vskip 0.26in
]
\preprintnotice

\begin{abstract}
In diffusion codecs, an index edit can increase feature error yet improve reconstruction. To explain this quantization--reconstruction mismatch, we measure the $L^2$ distance between reconstructions under shared noise. In this generative geometry, expected mean squared error (MSE) is the squared distance to the source. From the reconstruction residual, we derive an exact bound on how far the output can shift in each direction under an MSE budget. Linearizing the decoder also reveals a source-dependent quantization center. We combine expected MSE with contextual coding cost in generative entropy-constrained vector quantization (G-ECVQ). A learned predictor estimates relative MSE changes to guide add--remove--swap (ARS) search without trial decoding. We evaluate assignment and search separately on 200 Open Images crops. At one byte below the entropy-coded baseline, G-ECVQ gains 0.038~dB in PSNR over Contextual ECVQ, closing 59.4\% of the gap to the best measured maps on the same ARS lists. When targeting no MSE increase, ARS improves feasible savings over fixed lists (1.170 versus 0.760 bytes per crop), although 34.67\% of ARS decisions exceed the target. Both gains persist on Kodak and CLIC 2020 without refitting.
\end{abstract}

\section{Introduction}\label{sec:intro}
Nearest-neighbor vector quantization (VQ) selects the codeword closest to each encoder feature \citep{linde1980algorithm}. A diffusion decoder reconstructs the image from the entire index map and random noise. Does the map that minimizes feature error also minimize expected reconstruction error?

Suppose two images share the same unique nearest codeword at every site. Changing one index raises feature error for both. Yet for a given noise draw, the edit can move their common reconstruction closer to one source and farther from the other. If expected error falls for one source, the two criteria rank its maps in opposite order. We call this reversal \emph{quantization--reconstruction mismatch}.

\begin{figure*}[t]
\centering
\begingroup
\definecolor{giInk}{HTML}{1E3144}
\definecolor{giLine}{HTML}{425B6F}
\colorlet{giRate}{rdBlue!88!black}
\colorlet{giDist}{rdOrange!85!black}
\colorlet{giEdit}{rdGreen!84!black}
\begin{tikzpicture}[x=1pt,y=1pt,>=stealth,inner sep=0pt,outer sep=0pt,
  font=\sffamily\fontsize{8}{9.5}\selectfont,text=giInk,
  hd/.style={anchor=west,font=\sffamily\bfseries\fontsize{9}{10}\selectfont},
  tag/.style={font=\sffamily\fontsize{8}{9}\selectfont},
  block/.style={align=center,rounded corners=2pt,line width=.55pt,inner sep=1pt},
  rate/.style={block,draw=giRate!72,fill=rdBlue!5},
  dist/.style={block,draw=giDist!75,fill=rdOrange!5},
  edit/.style={block,draw=giEdit!75,fill=rdGreen!5},
  line/.style={draw=giLine,line width=.65pt},
  link/.style={line,->},guide/.style={line,densely dashed},
  rule/.style={draw=giLine!50,line width=.45pt},
  original/.style={circle,draw=giInk,fill=white,line width=1.1pt,minimum size=5.2pt},
  modified/.style={rectangle,draw=giEdit,fill=giEdit,minimum size=4.8pt},
  target/.style={circle,fill=giInk,minimum size=4.3pt}]
% (a) Schematic cross-sections. The feature-space radius is 20 and the
% reconstruction-space radius is 25. Both original points lie on the circles.
\node[hd] at (0,0) {(a) Generative quantization geometry};
\node[original] at (202,0) {};
\node[anchor=west] at (209,0) {Original};
\node[modified] at (252,0) {};
\node[anchor=west] at (259,0) {Edited};
\node[hd] at (307,0) {G-ECVQ objective};
\draw[rule] (0,-8)--(291,-8) (307,-8)--(484,-8);
% Ambient spaces of the two distance comparisons in Section 3.1.
\node at (66,-15.5) {\textbf{Euclidean feature space} $\mathbb R^{L\times d}$};
\node at (224,-15.5) {\textbf{Reconstruction Hilbert space} $\mathcal H$};
\begin{scope}[yshift=-5.5pt]
% Same two maps, different targets. In the first plane the edit moves out.
\coordinate (z) at (39,-42);
\coordinate (qzero) at (55,-30);
\coordinate (qm) at (98,-54);
\draw[giLine!68,densely dashed,line width=.6pt] (z) circle[radius=20pt];
\draw[line] (z)--(qzero);
\draw[line,giLine!70] (z)--(qm);
\draw[link,giEdit,line width=1.05pt,shorten >=3.8pt] (qzero)--(qm);
\node[target] at (z) {};
\node[original] at (qzero) {};
\node[modified] at (qm) {};
\node at (31,-42) {$z$};
\node at (62,-23) {$q_0$};
\node[anchor=west] at (104,-54) {$q_m$};
\node at (66,-74.5) {Higher feature error};
% Phi acts on each code tensor, with noise shared between alternatives.
\draw[link,line width=.85pt] (126,-42)--(166,-42);
\node at (146,-33) {$\Phi$};
\node[tag] at (146,-51) {Shared noise};
% At alpha=1 the original is on the boundary of the MSE ball centered at x.
\coordinate (src) at (209,-42);
\coordinate (pzero) at (229,-27);
\coordinate (pm) at (215,-56);
\filldraw[draw=giEdit!78,fill=rdGreen!8,line width=.6pt,densely dashed]
   (src) circle[radius=25pt];
\draw[link,shorten >=3.6pt] (src)--(pzero);
\draw[line,giLine!70] (src)--(pm);
\draw[link,giEdit,line width=1.05pt,shorten >=3.8pt] (pzero)--(pm);
\node[target] at (src) {};
\node[original] at (pzero) {};
\node[modified] at (pm) {};
\node at (201,-42) {$x$};
\node at (215,-29) {$r$};
\node[text=giEdit] at (228,-42) {$h$};
\node[anchor=west] at (236,-27) {$\Phi(q_0)$};
\node[anchor=west] at (235,-58) {$\Phi(q_m)$};
\node at (224,-74.5) {Lower reconstruction error};
\end{scope}
\node at (395.5,-33)
  {$\displaystyle\min_I\left\{
     \underbrace{\color{giDist}\|\Phi(q(I))-x\|_{\mathcal H}^2}_{\text{\color{giDist}Expected MSE}}
    +\lambda\underbrace{\color{giRate}R_\phi(I)}_{\text{\color{giRate}Rate (bits)}}
   \right\}$};
\draw[rule] (317,-56)--(474,-56);
\node at (395.5,-69) {$\Delta\DG=\|h\|^2+2\langle r,h\rangle$};
% (b) Edit proposals, rate and predicted distortion.
\node[hd] at (0,-94) {(b) Per-edit estimates};
\node[hd] at (175,-94) {(c) Adaptive search (ARS)};
\node[hd] at (333,-94) {(d) One list, two decisions};
\draw[rule] (0,-102)--(153,-102) (175,-102)--(313,-102) (333,-102)--(484,-102);
% Illustrative 4 x 4 crop. The outline marks a possible copy destination.
\begin{scope}[shift={(4,-106)},x=5.6pt,y=5.6pt]
  \foreach \row [count=\iy from 0] in
     {{1,1,1,2},{1,2,2,2},{3,3,2,2},{3,3,3,2}}{
    \foreach \v [count=\ix from 0] in \row {
      \ifcase\v\or\colorlet{itint}{rdBlue!80!giInk}\or
        \colorlet{itint}{rdBlue!24}\or\colorlet{itint}{rdGreen!54}\fi
      \fill[itint] (\ix,-\iy) rectangle ++(.92,-.92);
    }}
  \draw[giInk,line width=.65pt] (1,-1) rectangle ++(.92,-.92);
  \draw[white,line width=1.65pt] (.38,-1.46)--(1.43,-1.46);
  \draw[->,giInk,line width=.65pt] (.38,-1.46)--(1.65,-1.46);
\end{scope}
\node[align=center] at (91,-117) {\textbf{Frozen CoD}\quad $x\mapsto(z,I_0)$\\$16\times16$ index map};
\draw[link] (76.5,-128)--(76.5,-135);
\node[rate,minimum width=153pt,minimum height=29pt] (proposals) at (76.5,-149.5)
  {\textbf{\color{giRate}Rate model $p_\phi$}\\32 disjoint neighbor edits};
\draw[link] (proposals.south)--(76.5,-174);
\node[dist,minimum width=153pt,minimum height=29pt] (predictor) at (76.5,-188.5)
  {\textbf{\color{giDist}MSE predictor}\\One pass for all edits};
\node[text=giDist] (offline) at (76.5,-219) {Paired decodes (training only)};
\draw[link,giDist,dashed,shorten <=2pt] (offline.north)--(predictor.south);
% (c) The feedback updates the set of parents, never the predictor.
\node[align=center] at (238,-117) {\textbf{Initial masks}\\
  $K\in\{0,1,2,4,8,12,16,24,32\}$};
\draw[link] (238,-128)--(238,-135);
\node[edit,minimum width=126pt,minimum height=29pt] (rank) at (238,-149.5)
  {\textbf{\color{giEdit}Rank parent masks}\\
   $[\hat y_m-t]_+\!\downarrow\quad g^\top m\!\uparrow$};
\draw[link,giRate] (153,-145)--(175,-145);
\node[text=giRate] at (164,-138) {$g_i$};
\draw[link,giDist,rounded corners=1.6pt] (153,-188.5)--(164,-188.5)--(164,-157)--(175,-157);
\node[text=giDist] at (158.5,-177) {$d_i$};
\draw[link] (rank.south)--(238,-173);
% Only two bits of each mask are shown. Each move contributes a new mask.
\newcommand{\arsmove}[6]{%
  \begin{scope}[shift={(#1,-192)}]
    \node at (0,12) {\textbf{#2}};
    \foreach \xx/\state in {-16/#3,-10/#4,5/#5,11/#6}{
      \ifnum\state=1
        \filldraw[fill=giEdit,draw=giEdit,line width=.5pt] (\xx,-2.5) rectangle ++(5,5);
      \else
        \draw[giLine,line width=.55pt] (\xx,-2.5) rectangle ++(5,5);
      \fi}
    \draw[link] (-3.7,0)--(3.7,0);
  \end{scope}}
\arsmove{192}{Add}{0}{1}{1}{1}
\arsmove{238}{Remove}{1}{1}{0}{1}
\arsmove{284}{Swap}{1}{0}{0}{1}
\draw[link] (238,-197)--(238,-204);
\node[edit,minimum width=126pt,minimum height=20pt] (expand) at (238,-214)
  {\textbf{\color{giEdit}3 new masks per round}};
\draw[link,giEdit,rounded corners=2.8pt,line width=.9pt]
    (expand.east)--(313,-214)--(313,-157)--(301,-157);
\node[tag,rotate=90,fill=white,inner sep=2pt,text=giEdit] at (313,-186) {\textbf{6 rounds}};
% (d) Each arithmetic-coded candidate has both a measured length and a score.
% One shared column keeps all three boxes aligned, with 12pt gaps.
\begin{scope}[decision/.style={anchor=east,minimum width=134pt,minimum height=30pt}]
\node[rate,decision] (files) at (484,-125)
  {\textbf{\color{giRate}Arithmetic coding}\\27 file sizes $B_\phi(I_m)$ (bytes)};
\node[block,densely dashed,draw=giLine!75,decision] (fixed) at ([yshift=-42pt]files.east)
  {\textbf{Fixed length (evaluation)}\\Lowest predicted MSE};
\node[edit,decision] (choose) at ([yshift=-42pt]fixed.east)
  {\textbf{\color{giEdit}MSE budget $\alpha$}\\Shortest eligible file};
\end{scope}
\draw[link,giEdit,rounded corners=2pt] (rank.east)--(313,-149.5)
  |-(files.west);
\node[text=giEdit] at (331.5,-118) {$\mathcal L$};
\coordinate (fork) at (338,0);
\draw[link,rounded corners=2pt] (files.south)--++(0,-6pt)-|(fork |- choose.west)--(choose.west);
\draw[link,densely dashed] (fork |- fixed.west)--(fixed.west);
\fill[giLine] (fork |- fixed.west) circle (1.1pt);
% Only the selected file is transmitted.
\draw[rule,dashed] (0,-232)--(484,-232);
\node[hd] at (0,-247) {Decoder};
\node at (85,-247) {Output $\hat x$};
\node at (193,-247) {Frozen generator $G(q(I_m);s)$};
\node at (343,-247) {Arithmetic decoding with $p_\phi$};
\draw[link] (choose.south)--(417,-247)--(399,-247);
\draw[link] (286,-247)--(253,-247);
\node[tag,fill=white,inner sep=1pt] at (269.5,-240) {$I_m$};
\draw[link] (133,-247)--(108,-247);
\node[tag,anchor=west] at (423,-240) {One file};
\end{tikzpicture}
\endgroup
\caption{\textbf{How G-ECVQ selects an index map.}
(a) An edit can increase feature error yet lower expected MSE. The shaded disk marks the feasible region at $\alpha=1$.
(b,c) Estimated bit savings and predicted MSE changes guide add--remove--swap (ARS) search without trial decoding.
(d) We use one list to minimize predicted MSE at fixed length or select the shortest eligible file for each budget.}
\label{fig:framework}
\end{figure*}
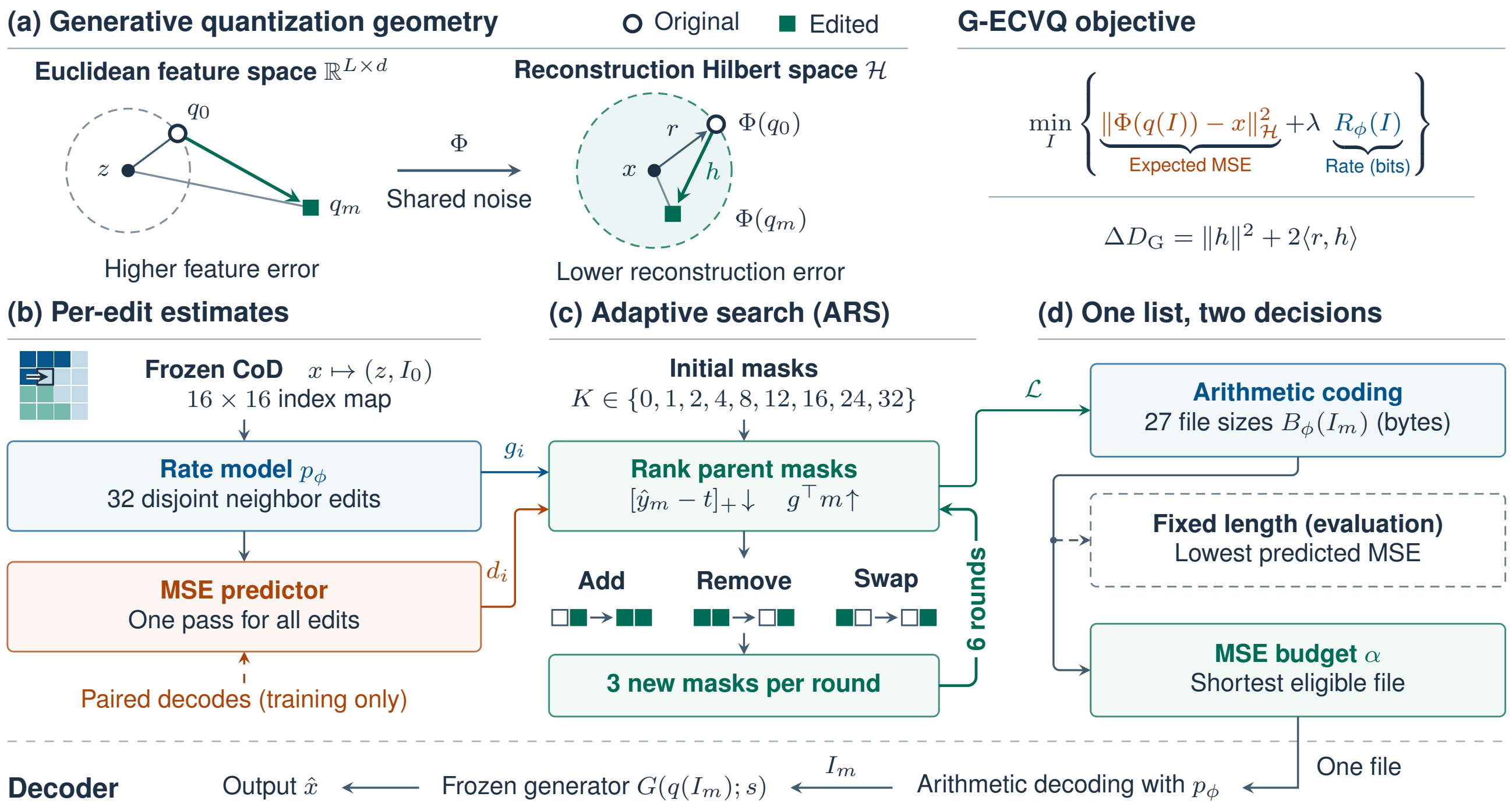

To explain this reversal, we compare reconstructions in $L^2$ as functions of shared noise. Expected mean squared error (MSE) is the squared distance to the source, viewed as a constant function. In \cref{fig:framework}(a), the residual $r$ points from the source to the original reconstruction. A shift $h$ lowers expected MSE exactly when $-2\langle r,h\rangle>\|h\|^2$. Thus even a shift toward the source can be too large. Linearizing the decoder shows why different residuals can yield distinct quantization centers even for images sharing an index map.

We seek the shortest file whose reconstruction meets an MSE budget. CoD \citep{jia2026cod} uses 256 four-bit indices per $512\times512$ image, a fixed payload of 128 bytes. With contextual coding, however, an edit can change the cost of later indices. We extend entropy-constrained vector quantization (ECVQ) \citep{chou1989ecvq,kossentini1996conditional} to this setting. Generative ECVQ (G-ECVQ) balances expected MSE against the contextual cost of the full map.

To avoid repeated diffusion sampling for each candidate, we train a predictor on paired reconstructions to estimate relative MSE changes. These predictions and estimated bit savings guide add--remove--swap (ARS) search, which can undo or replace earlier edits (\cref{fig:framework}, panels b and c).

At one byte below the entropy-coded baseline, G-ECVQ improves mean PSNR over Contextual ECVQ (C-ECVQ), which minimizes feature error on the same list at that length. At the original MSE target, ARS improves feasible byte savings over fixed lists. On Open Images, most of this gain comes from selecting shorter feasible files more often. Both gains persist on Kodak and CLIC 2020 without refitting, although individual decisions can exceed the budget.

We make three contributions.
\begin{itemize}
\item \textbf{Generative quantization geometry} (\cref{sec:mismatch}). We characterize when finite edits lower expected MSE and derive a source-dependent local quantization center.
\item \textbf{Generative entropy-constrained vector quantization (G-ECVQ)} (\cref{sec:gecvq}). We combine expected MSE with contextual rate and derive an exact directional bound on output shifts under an MSE budget.
\item \textbf{Adaptive discrete index optimization} (\cref{sec:method}). With CoD frozen, one predictor pass guides ARS without trial decoding. We reuse measured file lengths across five budgets.
\end{itemize}

\section{Related Work}\label{sec:related}
\paragraph{Entropy-constrained quantization.}
ECVQ balances distortion against index entropy \citep{chou1989ecvq}. Conditional coding exploits dependencies among residual VQ indices \citep{kossentini1996conditional}, and learned priors model similar dependencies in discrete image representations \citep{oord2017neural,elnouby2023image}. Nonlinear transform coding connects ECVQ to learned compression \citep{balle2021nonlinear}. NVTC adjusts latent quantization boundaries according to coding cost \citep{feng2023nvtc}, while RDVQ uses a differentiable relaxation to train the encoder with a rate penalty \citep{jiang2026rdvq}. We study index reassignment under an expected MSE budget with the diffusion codec frozen.

\paragraph{Generative image compression.}
At low rates, realistic reconstructions can differ substantially from the source \citep{blau2019rethinking,mentzer2020high}. DLF encodes semantics and detail through interacting branches \citep{xue2025dlf}. Diffusion codecs convey source information through text and sketches \citep{lei2023text}, noisy states \citep{theis2022lossy}, or noise vectors selected during reverse diffusion \citep{ohayon2025ddcm}. Others condition sampling on compressed visual features \citep{careil2024towards,li2025diffeic}. CoD encodes its conditioning features as a grid of codebook indices \citep{jia2026cod}. We edit this grid before sampling, keeping the codebook and decoder fixed.

\paragraph{Decoder-induced geometry.}
The choice of metric can change nearest-neighbor rankings \citep{weinberger2009distance}. In quantization, a local quadratic approximation to distortion can define a metric \citep{linder1999source}. In generative models, the decoder Jacobian induces a local metric \citep{arvanitidis2018latent} used to compute geodesics on the generated manifold \citep{shao2018riemannian}. Probabilistic decoders can also induce metrics through Fisher information \citep{arvanitidis2022pulling}. For finite edits, we relate output shifts under shared noise to the original reconstruction residual. Linearizing the decoder reveals how this residual shifts the local quantization center.

\paragraph{Optimization at encoding time.}
Iterative inference refines an image's latent representation \citep{yang2020inference}, and Code Editing also adjusts quantization \citep{gao2022flexible}. To avoid repeated decoding, \citet{schafer2021optimized} use a polynomial to estimate the squared difference between an autoencoder's outputs before and after quantization. Two shifts of equal magnitude can have opposite effects on reconstruction MSE, depending on their alignment with the residual. We therefore use paired reconstructions to train a predictor of the signed relative change in expected MSE.

\section{Generative Quantization Geometry}\label{sec:mismatch}
\subsection{Two nearest-neighbor problems}\label{sec:setup}
For a source $x\in\mathbb R^n$, let $z=F(x)$ denote its encoder features, one $d$-vector at each of $L$ sites. A frozen codebook $\CB=\{e_j\}_{j=1}^V\subset\mathbb R^d$ maps each index grid $I\in[V]^L$ to $q(I)=(e_{i_1},\ldots,e_{i_L})$. To compare reconstructions, we decode all maps with the same noise draws $s\sim P_S$ \citep{glasserman1992common}. Assuming finite second moments, define
\begin{equation}
 \begin{aligned}
 \Phi(q)&=G(q;\cdot)\in\mathcal H=L^2(P_S;\mathbb R^n),\\
 \langle u,v\rangle_{\mathcal H}&=\tfrac1n\E_s[u_s^\top v_s].
 \end{aligned}
 \label{eq:phi}
\end{equation}
Under this coupling, $d_{\rm gen}(p,q)=\|\Phi(p)-\Phi(q)\|_{\mathcal H}$ defines a pseudometric on code tensors that accounts for any output rounding (\cref{app:derivation}).

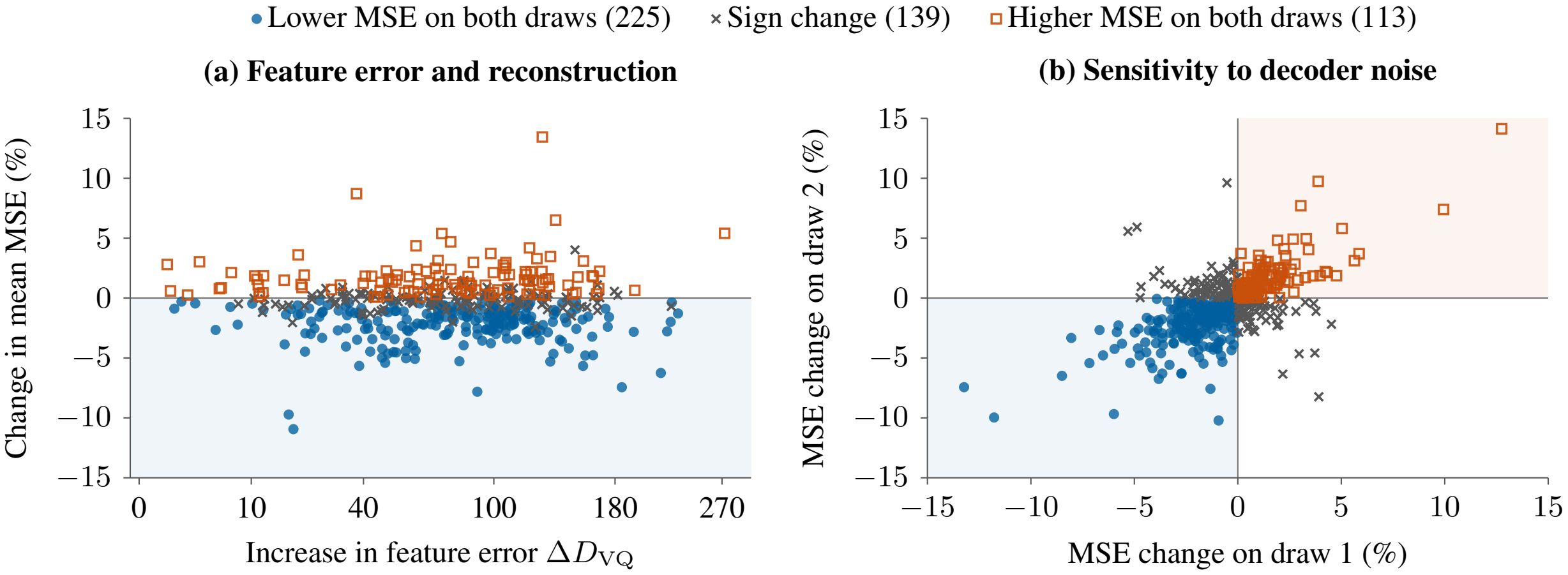
\begin{figure*}[t]
\centering
\begingroup
\pgfplotsset{
  mmAxes/.style={scale only axis,anchor=south west,width=183pt,height=106pt,
    axis lines*=left,axis on top,axis line style={black!65,thin},tick align=outside,
    tick style={black!65,thin},major tick length=2pt,tick label style={font=\footnotesize},
    label style={font=\small},scaled ticks=false,
    title style={font=\small\bfseries},enlarge x limits=false,enlarge y limits=false},
  mmBetter/.style={only marks,mark=*,mark size=1.31pt,color=rdBlue,opacity=.78},
  mmWorse/.style={only marks,mark=square,mark size=1.38pt,line width=.65pt,color=rdOrange,opacity=.9},
  mmChange/.style={only marks,mark=x,mark size=1.75pt,line width=.68pt,color=black!66}}
\begin{tikzpicture}
\begin{axis}[mmAxes,at={(0,0)},xmin=-.25,xmax=17.25,ymin=-15,ymax=15,
  xtick={0,3.16228,6.32456,10,13.41641,16.43168},xticklabels={0,10,40,100,180,270},
  ytick={-15,-10,...,15},title={(a) Feature error and reconstruction},
  xlabel={Increase in feature error $\Delta \DV$},
  ylabel={Change in mean MSE (\%)},
  legend columns=3,legend style={font=\small,anchor=south,at={(1.14,1.22)},draw=none,
    inner sep=0pt,/tikz/every even column/.append style={column sep=10pt}}]
\fill[rdBlue!6] (axis cs:-.25,-15) rectangle (axis cs:17.25,0);
\draw[black!55,thin] (axis cs:-.25,0)--(axis cs:17.25,0);
\addplot[mmBetter] table[x expr=sqrt(\thisrow{feature}),y=delta]{figures/dot-better.dat};
\addlegendentry{Lower MSE on both draws (225)}
\addplot[mmChange] table[x expr=sqrt(\thisrow{feature}),y=delta]{figures/dot-switch.dat};
\addlegendentry{Sign change (139)}
\addplot[mmWorse] table[x expr=sqrt(\thisrow{feature}),y=delta]{figures/dot-worse.dat};
\addlegendentry{Higher MSE on both draws (113)}
\end{axis}
\begin{axis}[mmAxes,at={(235pt,0pt)},xmin=-15,xmax=15,ymin=-15,ymax=15,
  xtick={-15,-10,...,15},ytick={-15,-10,...,15},title={(b) Sensitivity to decoder noise},
  xlabel={MSE change on draw 1 (\%)},ylabel={MSE change on draw 2 (\%)}]
\fill[rdBlue!6] (axis cs:-15,-15) rectangle (axis cs:0,0);
\fill[rdOrange!6] (axis cs:0,0) rectangle (axis cs:15,15);
\draw[black!55,thin] (axis cs:-15,0)--(axis cs:15,0) (axis cs:0,-15)--(axis cs:0,15);
\addplot[mmBetter] table[x=first,y=second]{figures/dot-better.dat};
\addplot[mmChange] table[x=first,y=second]{figures/dot-switch.dat};
\addplot[mmWorse] table[x=first,y=second]{figures/dot-worse.dat};
\end{axis}
\end{tikzpicture}
\endgroup
\caption{\textbf{Quantization--reconstruction mismatch on Open Images.}
We plot 477 distinct image--map pairs from 196 test crops. In each pair, G-ECVQ (ARS) saves one byte over \mbox{VQ + Entropy} while increasing feature error at every edited site.
(a) Relative to the original map, mean MSE over two noise draws falls for 301 pairs (shaded). The horizontal axis uses a square-root scale.
(b) For 139 pairs, the MSE change reverses sign between draws (\cref{app:scatter}).}
\label{fig:geometry}
\end{figure*}

Ordinary VQ and minimum-MSE assignment rank the same maps in different spaces. Viewing $x$ as the constant function $s\mapsto x$, we define
\begin{equation}
 \begin{aligned}
 \DV(I)&=\|q(I)-z\|^2,\\
 \DG(I;x)&=\|\Phi(q(I))-x\|_{\mathcal H}^2.
 \end{aligned}
 \label{eq:dg}
\end{equation}
The nearest-codeword rule $I_{\rm NN}\in\arg\min_I\DV(I)$ targets $z$ in feature space. The generative rule $I_{\rm G}\in\arg\min_I\DG(I;x)$ targets $x$ in $\mathcal H$. In finite precision, the codec's actual assignment $I_0$ can differ from $I_{\rm NN}$.

To compare $I$ with $I_0$, set $q_0=q(I_0)$ and define the baseline residual $r=\Phi(q_0)-x$ and output shift $h=\Phi(q(I))-\Phi(q_0)$. Expanding $\Delta\DG=\DG(I;x)-\DG(I_0;x)$ gives
\begin{equation}
 \Delta\DG=\underbrace{\|h\|_{\mathcal H}^2}_{A}
              +\underbrace{2\langle r,h\rangle_{\mathcal H}}_{B}.
 \label{eq:exact}
\end{equation}
Expected MSE falls exactly when residual compensation outweighs the shift energy ($-B>A$). If feature error rises, the rankings disagree. \Cref{fig:geometry}(a) illustrates this reversal for the selected maps in \cref{sec:matched}. Panel~(b) shows sign changes across noise draws.

\paragraph{Direction and magnitude.}
We omit the $\mathcal H$ subscript for output quantities. For $D_0=\|r\|^2>0$ and $h\ne0$, define the alignment and relative magnitude of $h$ with respect to $-r$ by
\begin{equation}
 c_h=-\frac{\langle r,h\rangle}{\|r\|\|h\|},\qquad
 a_h=\frac{\|h\|}{\|r\|}.
 \label{eq:ac}
\end{equation}
Then \cref{eq:exact} becomes
\begin{equation}
 \frac{\Delta\DG}{D_0}=a_h^2-2a_hc_h=(a_h-c_h)^2-c_h^2 .
 \label{eq:ac-change}
\end{equation}
Even with positive alignment, an edit increases MSE if $a_h>2c_h$. A discrete encoder cannot freely rescale $h$. Removing an edit can change both its direction and its magnitude.

\subsection{Decoder-induced local geometry}\label{sec:geometry}
To derive a local target in code space, we use a mean-square differentiable extension of the unrounded decoder. Here $\Phi$ and $r$ refer to this extension. With $J_s$ its Jacobian at $q_0$, define
\begin{equation}
 M_G=\tfrac1n\E_s[J_s^\top J_s],\qquad
 b_G=\tfrac1n\E_s[J_s^\top r_s].
 \label{eq:metric}
\end{equation}
The squared output shift satisfies $d_{\rm gen}^2(q_0,q_0+\delta)=\delta^\top M_G\delta+o(\|\delta\|^2)$. Off-diagonal blocks of $M_G$ can couple sites. For the linearized decoder, the change in expected MSE is the Gauss--Newton score $2b_G^\top\delta+\delta^\top M_G\delta$. Completing the square identifies its center.

\begin{proposition}[Local quantization center]\label{prop:center}
If $J_s$ and $r_s$ have finite second moments, then $b_G\in\operatorname{range}(M_G)$. Let $\dagger$ denote the Moore--Penrose pseudoinverse and define
\begin{equation}
 \delta_\star=-M_G^\dagger b_G,\qquad z_G=q_0+\delta_\star .
 \label{eq:center}
\end{equation}
For $\delta=q(I)-q_0$, the score satisfies
\begin{equation}
 \Delta\DG^{\rm GN}(\delta)
 =\|q(I)-z_G\|_{M_G}^2-\|q_0-z_G\|_{M_G}^2 ,
 \label{eq:centered}
\end{equation}
where $\|u\|_{M_G}^2=u^\top M_G u$. The shift $\delta_\star$ has minimum Euclidean norm among unconstrained minimizers.
\end{proposition}

Sources sharing $I_0$ have the same $M_G$, yet their residuals can yield different $b_G$ and hence different centers $z_G$. An edit can reduce the distance to $z_G$ in the decoder seminorm while increasing the Euclidean distance to $z$. For finite edits, however, a lower score need not imply lower MSE (Appendix~\ref{app:derivation}). We train on rounded reconstructions and use no decoder Jacobian at encoding time.

\section{Generative Entropy-Constrained Vector Quantization}\label{sec:gecvq}
\subsection{Contextual cost and assignment}
Contextual coding can assign fewer bits to more predictable maps. We use a causal Transformer that conditions each index on its predecessors \citep{minnen2018joint}, yielding the ideal bit cost
\begin{equation}
 p_\phi(I)=\prod_{t=1}^L p_\phi(i_t\mid I_{<t}),\quad
 R_\phi(I)=-\log_2 p_\phi(I).
 \label{eq:rate}
\end{equation}

We fit the model to the original maps by maximum likelihood and freeze it during reassignment. An edit can change the coding costs of all subsequent indices (\cref{eq:context}).

Under this rate model, C-ECVQ penalizes feature error $\DV$. G-ECVQ balances expected reconstruction MSE $\DG$ (\cref{eq:dg}) against contextual rate,
\begin{equation}
 \min_{I\in[V]^L}\|\Phi(q(I))-x\|_{\mathcal H}^2+\lambda R_\phi(I),\quad\lambda\geq0.
 \label{eq:gecvq}
\end{equation}
For candidates $\mathcal A(x)$ around $I_0$, we substitute the Gauss--Newton score from \cref{eq:centered} and drop constants to obtain the local assignment rule
\begin{equation}
 \widetilde I_\lambda\in\arg\min_{I\in\mathcal A(x)}
 \left\{\|q(I)-z_G\|_{M_G}^2+\lambda R_\phi(I)\right\}.
 \label{eq:local-assignment}
\end{equation}
At $\lambda=0$, the local rule selects a nearest candidate to $z_G$ in the decoder seminorm. For an identity decoder with $x=z$, this recovers ordinary VQ on the candidate set. For $\lambda>0$, a lower rate can offset a larger distance to $z_G$.

\subsection{Distortion-constrained operating points}
We select files by their actual arithmetic-coded length $B_\phi(I)$ in bytes, including the header, termination and padding. Even with exact lengths, varying $\lambda$ in a Lagrangian objective \citep{shoham1988efficient} can miss discrete operating points above the lower convex hull \citep{yoo1996hybrid}.

At fixed length we compare assignments by distortion alone (\cref{eq:matched-assignment}). Given a relative MSE budget $\alpha$ and edit cap $K$, we instead seek the shortest feasible file,
\begin{equation}
\begin{aligned}
 I^*_{\alpha,K} &\in\arg\min_{I\in\mathcal A(x)} B_\phi(I)\\
 &\text{s.t.}\quad \DG(I;x) \leq\alpha\DG(I_0;x),\\
 & \quad\quad ~ d_H(I,I_0) \leq K .
\end{aligned}
\label{eq:constraint}
\end{equation}
Here $d_H$ counts edited sites. Including $I_0$ ensures feasibility for $\alpha\ge1$. For fixed $\mathcal A(x)$ and $K$, relaxing the MSE budget cannot increase the optimal file length.

\paragraph{Exact feasible region.}
For $D_0>0$, $\alpha\ge1$ and $h\ne0$, \cref{eq:ac-change} gives an equivalent form of the MSE constraint,
\begin{equation}
 0<a_h\le c_h+\sqrt{c_h^2+\alpha-1}.
 \label{eq:region}
\end{equation}
At $\alpha=1$, a nonzero shift must point toward the source ($c_h>0$) and satisfy $a_h\le2c_h$. A zero shift always qualifies and is the only feasible shift when $D_0=0$. \Cref{eq:region} also applies to rounded outputs and empirical averages over shared draws (\cref{sec:expand}).

\paragraph{Local interpretation.}
With $D_0$ evaluated for the continuous decoder, the local approximation in \cref{eq:centered} gives
\begin{equation}
 \|q(I)-z_G\|_{M_G}^2
 \leq \|q_0-z_G\|_{M_G}^2+(\alpha-1)D_0 .
 \label{eq:center-budget}
\end{equation}
At $\alpha=1$ the original map attains equality. For $\alpha>1$ the allowance scales with the full residual energy, including the part that linearized edits cannot remove (\cref{eq:irreducible-local}).

For finite edits, evaluating \cref{eq:region} requires trial reconstructions. We therefore learn to predict relative MSE changes from encoder features and proposed edits (\cref{sec:surrogate}).

\section{Adaptive Discrete Index Optimization}\label{sec:method}
\subsection{Spatially constrained candidate generation}\label{sec:candidate}
Copying a neighboring index can make a region more predictable. We consider both directions of each horizontal or vertical pair with distinct indices and nearby codewords (\cref{app:expand}). An edit $a=(t,j)$ copies the neighbor's index $j$ to site $t$, producing $I_0^a$.

We estimate the saving $g(a)$ in bits over the full map. Edits with $g(a)>0$ precede those with $g(a)\leq0$. Within each group we rank edits by decreasing $s_a$,
\[
\begin{aligned}
 g(a)&=R_\phi(I_0)-R_\phi(I_0^a),\\
 s_a&=g(a)-0.02[\Delta Q_a]_+ ,
\end{aligned}
\]
where $\Delta Q_a=\DV(I_0^a)-\DV(I_0)$. Feature error helps rank individual proposals, while predicted MSE changes guide the search over combinations.

We scan the ranked edits, accepting a copy only if both sites are unused. We stop at 32 edits or send the entropy-coded original if fewer qualify. A mask $m\in\{0,1\}^{32}$ defines $I_m$ by activating edits $a_i$ with $m_i=1$. Disjoint pairs make the result independent of edit order and give $d_H(I_m,I_0)=\|m\|_0$. With $K=32$, this still leaves $2^{32}$ masks.

\subsection{Predicting distortion without trial decoding}\label{sec:surrogate}
For $D_0>0$ and a nonzero shift $h_m=\Phi(q(I_m))-\Phi(q_0)$, \cref{eq:ac-change} gives the relative MSE change in percentage points,
\[
 y_m=100\,\frac{\DG(I_m;x)-D_0}{D_0}
     =100\bigl(a_{h_m}^2-2a_{h_m}c_{h_m}\bigr).
\]
A zero shift gives $y_m=0$. We learn the combined effect of shift magnitude and alignment with $-r$ from paired reconstructions.

A bidirectional Transformer processes all action features $X$ together. Each action contributes the codeword difference, the original quantization residual and scalars for position, spatial context, feature error and rate. The \emph{Additive} predictor scores a mask by
\begin{equation}
 \hat y_m=d(X)^\top m=\sum_i m_i d_i(X).
 \label{eq:split-score}
\end{equation}
Attention lets each cost $d_i(X)$ depend on all proposals. These costs stay fixed during search, although the true effect of an edit can depend on earlier edits (\cref{eq:dynamic-true}). We test explicit interactions in \cref{app:controls}.

Offline, we decode each training map and its original with two shared noise draws. Their mean MSEs give the target $100(\bar D_m/\bar D_0-1)$. We train first on single edits, then apply smooth L1 losses to single edits, complete masks and differences between masks linked by one addition, removal or swap. These differences also supervise edits never measured alone (\cref{app:split-study}).

\subsection{Adaptive add--remove--swap search}\label{sec:search}
ARS starts from nine prefixes of the ranked edits, including the empty and full masks. Each round ranks parents by predicted excess over a reference $t$, breaking ties by estimated savings,
\[
 [\hat y_m-t]_+\ \text{(ascending)},\qquad
 g^\top m\ \text{(descending)},
\]
where $g_i=g(a_i)$. Masks above $t$ remain eligible because later moves may lower distortion. The reference varies by round independently of the requested budget $\alpha$ (\cref{alg:ars}).

\emph{Add} activates an unused edit, \emph{Remove} undoes an active edit, and \emph{Swap} exchanges an active edit for an unused one. Each round adds one mask per move type by scanning parents in rank order and taking the first unseen neighbor. A move $\Delta m$ changes the score by $d(X)^\top\Delta m$, so reranking needs no further predictor pass.

Six rounds yield a list $\mathcal L$ of $9+6\times3=27$ masks. To match this evaluation budget, Fixed List (Fixed) constructs 27 masks from single edits, prefixes and alternative subsets without consulting the predictor (\cref{app:expand}).

\subsection{Budget-aware selection}\label{sec:selection}
Edits can change one another's coding contexts, so $g^\top m$ only approximates joint savings. For rate--distortion comparisons we arithmetic-code each map in $\mathcal L$ once and reuse its length across all five budgets.

The MSE constraint in \cref{eq:constraint} requires $y_m\le100(\alpha-1)$. We substitute the prediction plus a safety margin $\tau_\alpha$ and select the shortest eligible file,
\begin{align}
 \mathcal F_\alpha &= \{0\}\cup
 \{m\in\mathcal L:\hat y_m+\tau_\alpha\le 100(\alpha-1)\},
 \label{eq:calibrated-set}\\
 m_\alpha^\star &\in \arg\min_{m\in\mathcal F_\alpha} B_\phi(I_m).
 \label{eq:file-selection}
\end{align}
Ties favor lower predicted MSE, then fewer edits and finally the smaller mask ID. We transmit only the selected file. The decoder recovers its index map and runs the frozen generator.

The empty mask guarantees a file no longer than the entropy-coded original. Budget compliance, however, depends on prediction accuracy. We calibrate $\tau_\alpha$ for each policy, fit and budget, targeting at most 20\% violations on development images (\cref{tab:calibration-margins}). We assess compliance on held-out images (\cref{sec:budget-results}).

\section{Experiments}\label{sec:experiments}
\subsection{Evaluation protocol}

\begin{table*}[!t]
\centering\small
\caption{\textbf{Compression at the original MSE target ($\alpha=1$).} On each ARS list, C-ECVQ matches the length chosen by G-ECVQ. Bold marks the better mean of the two. The oracle takes the shortest feasible file. Saved is relative to 132 bytes. Joint success and FBS use \mbox{VQ + Entropy} as the baseline.}
\label{tab:overall}
\setlength{\tabcolsep}{3pt}
\begin{tabular*}{\linewidth}{@{\extracolsep{\fill}}clcccccccc@{}}
\toprule
\multirow{3}{*}[-2pt]{Dataset} & \multirow{3}{*}[-2pt]{Method} & \multicolumn{2}{c}{Rate} & \multicolumn{3}{c}{Reconstruction Quality} & \multicolumn{3}{c@{}}{Budget Performance}\\
\cmidrule(lr){3-4}\cmidrule(lr){5-7}\cmidrule(lr){8-10}
& & Bytes & Saved & PSNR & LPIPS & DISTS & Violations & Joint success & FBS\\
& & $\downarrow$ & (\%)\,$\uparrow$ & (dB)\,$\uparrow$ & $\downarrow$ & $\downarrow$ & (\%)\,$\downarrow$ & (\%)\,$\uparrow$ & (B)\,$\uparrow$\\
\midrule
\multirow{5}{*}[-2pt]{\shortstack{Open Images\\[2pt]($n=200$)}} & VQ (CoD) & 132.000 & 0.00 & 16.443 & 0.43102 & 0.200258 & --- & --- & ---\\
 & VQ + Entropy & 112.300 & 14.92 & 16.443 & 0.43102 & 0.200258 & --- & --- & ---\\
\cmidrule(lr){2-10}
 & \emph{Oracle} & 109.202 & 17.27 & 16.538 & 0.43032 & 0.200195 & 0.00 & 84.00 & 3.098\\
 & C-ECVQ & 109.877 & 16.76 & 16.420 & 0.43226 & 0.200832 & 43.17 & 36.00 & 1.022\\
 & \textbf{G-ECVQ} & 109.877 & 16.76 & \textbf{16.461} & \textbf{0.43166} & \textbf{0.200748} & \textbf{34.67} & \textbf{47.00} & \textbf{1.170}\\
\midrule
\multirow{5}{*}[-2pt]{\shortstack{Kodak\\[2pt]($n=24$)}} & VQ (CoD) & 132.000 & 0.00 & 16.301 & 0.43538 & 0.186616 & --- & --- & ---\\
 & VQ + Entropy & 117.542 & 10.95 & 16.301 & 0.43538 & 0.186616 & --- & --- & ---\\
\cmidrule(lr){2-10}
 & \emph{Oracle} & 114.431 & 13.31 & 16.402 & 0.43294 & 0.186488 & 0.00 & 86.11 & 3.111\\
 & C-ECVQ & 114.806 & 13.03 & 16.282 & 0.43440 & 0.187209 & 40.28 & 47.22 & 1.306\\
 & \textbf{G-ECVQ} & 114.806 & 13.03 & \textbf{16.323} & \textbf{0.43401} & \textbf{0.186699} & \textbf{29.17} & \textbf{58.33} & \textbf{1.458}\\
\midrule
\multirow{5}{*}[-2pt]{\shortstack{CLIC 2020\\[2pt]($n=64$)}} & VQ (CoD) & 132.000 & 0.00 & 17.004 & 0.42495 & 0.207345 & --- & --- & ---\\
 & VQ + Entropy & 113.625 & 13.92 & 17.004 & 0.42495 & 0.207345 & --- & --- & ---\\
\cmidrule(lr){2-10}
 & \emph{Oracle} & 110.255 & 16.47 & 17.070 & 0.42777 & 0.208826 & 0.00 & 86.98 & 3.370\\
 & C-ECVQ & 111.578 & 15.47 & 16.979 & 0.42631 & \textbf{0.207662} & 42.19 & 32.29 & 0.786\\
 & \textbf{G-ECVQ} & 111.578 & 15.47 & \textbf{17.022} & \textbf{0.42607} & 0.207688 & \textbf{34.38} & \textbf{42.71} & \textbf{0.964}\\
\bottomrule
\end{tabular*}
\end{table*}

% Both figures use the same paired main-test measurements.
% Columns lo/hi contain distances from each estimate to its interval endpoints.
\newcommand{\gecvqSearchAxes}{%
	\pgfplotsset{
		testAxis/.style={scale only axis,height=96pt,anchor=south west,
			axis lines*=left,axis line style={black!65,thin},tick align=outside,
			tick style={black!65,thin},major tick length=2.3pt,scaled ticks=false,
			tick label style={font=\footnotesize},label style={font=\small},
			ymajorgrids,major grid style={black!14,line width=0.35pt},
			enlarge x limits=false,enlarge y limits=false},
		testRD/.style={testAxis,ymin=15.94,ymax=16.57,
			ytick={16.0,16.1,...,16.5},
			yticklabel style={/pgf/number format/fixed,/pgf/number format/fixed zerofill,
				/pgf/number format/precision=1}},
		testBudget/.style={testAxis,width=194pt,xmin=.50,xmax=5.50,
			xtick={1,...,5},xticklabels={1.00,1.02,1.05,1.10,1.20},xlabel={MSE budget $\alpha$}},
		testFixed/.style={color=rdOrange,line width=1.05pt,mark=square*,
			mark size=2.15pt,mark options={solid,fill=rdOrange,draw=white,line width=.32pt}},
		testArs/.style={color=rdBlue,line width=1.1pt,mark=*,mark size=2.25pt,
			mark options={solid,fill=rdBlue,draw=white,line width=.32pt}},
		testOFixed/.style={color=rdOrange!85!black,line width=.9pt,dashed,mark=square*,
			mark size=2.05pt,mark options={solid,fill=white,line width=.85pt}},
		testOArs/.style={color=rdBlue!85!black,line width=.9pt,dashed,mark=*,
			mark size=2.15pt,mark options={solid,fill=white,line width=.85pt}},
		testEntropy/.style={only marks,color=black!70,mark=diamond*,mark size=3pt},
		testOriginal/.style={only marks,color=black,mark=x,mark size=2.65pt,line width=1.05pt},
		testCI/.style={only marks,error bars/.cd,y dir=both,y explicit,
			error bar style={solid,line width=.83pt},error mark options={rotate=90,solid,mark size=1.9pt}}}%
}

\begin{figure*}[!t]
	\centering
	\begingroup
	\gecvqSearchAxes
	% G-ECVQ minus Contextual ECVQ at the same per-image, per-fit byte count.
	% Table matched-detail, five budgets in ascending order. Error columns
	% store distances to the lower and upper paired interval endpoints in dB.
	\begin{tikzpicture}
		\begin{axis}[testRD,at={(0pt,0pt)},width=104pt,
			xmin=3.18,xmax=3.44,xtick={3.20,3.25,...,3.45},
			xticklabel style={/pgf/number format/fixed,/pgf/number format/fixed zerofill,
				/pgf/number format/precision=2},
			ylabel={PSNR (dB)},legend columns=6,
			legend style={at={(1.930,1.265)},anchor=south,draw=none,inner sep=0pt,
				font=\small,nodes={inner xsep=1.5pt},
				/tikz/every even column/.append style={column sep=11pt}}]
			\addlegendimage{testOriginal}\addlegendentry{\hspace{2pt}VQ (CoD)}
			\addlegendimage{testEntropy}\addlegendentry{\hspace{2pt}VQ + Entropy}
			\addlegendimage{testFixed}\addlegendentry{G-ECVQ (Fixed)}
			\addlegendimage{testArs}\addlegendentry{G-ECVQ (ARS)}
			\addlegendimage{testOFixed}\addlegendentry{Oracle (Fixed)}
			\addlegendimage{testOArs}\addlegendentry{Oracle (ARS)}
			\addplot[testOFixed,forget plot] table[x=rate,y=psnr]{figures/oracle-fixed-data.dat};
			\addplot[testOArs,forget plot] table[x=rate,y=psnr]{figures/oracle-ars-data.dat};
			\addplot[testFixed,forget plot] table[x=rate,y=psnr]{figures/search-fixed-data.dat};
			\addplot[testArs,forget plot] table[x=rate,y=psnr]{figures/search-ars-data.dat};
			\addplot[testEntropy,forget plot] coordinates {(3.427124023,16.44314641)};
		\end{axis}
		% Same scale on both sides of the break, 400pt per 0.001 bpp.
		\begin{axis}[testRD,at={(112pt,0pt)},width=20pt,axis y line=none,
			xmin=4.005,xmax=4.055,xtick={4.03},xticklabels={4.03}]
			\addplot[testOriginal] coordinates {(4.028320312,16.44314641)};
		\end{axis}
		\draw[black!75,line width=.7pt] (104.7pt,-2.4pt)--(107.7pt,2.4pt)
		(108.3pt,-2.4pt)--(111.3pt,2.4pt);
		\node[font=\small] at (66pt,-21.6pt) {Rate ($10^{-3}$ bpp)};
		\node[font=\small\bfseries] at (66pt,108pt) {(a) Rate and fidelity};
		\begin{axis}[testBudget,at={(174.5pt,0pt)},width=112pt,
			ymin=20,ymax=105,ytick={20,40,...,100},ylabel={Successes (\%)}]
			\addplot[testFixed,mark size=1.85pt,testCI] table[x expr=\thisrow{level}-.30,y=joint,y error minus=jlo,y error plus=jhi]{figures/search-fixed-data.dat};
			\addplot[testArs,mark size=1.95pt,testCI] table[x expr=\thisrow{level}-.10,y=joint,y error minus=jlo,y error plus=jhi]{figures/search-ars-data.dat};
			\addplot[testOFixed,mark size=1.7pt,testCI] table[x expr=\thisrow{level}+.10,y=joint,y error minus=jlo,y error plus=jhi]{figures/oracle-fixed-data.dat};
			\addplot[testOArs,mark size=1.8pt,testCI] table[x expr=\thisrow{level}+.30,y=joint,y error minus=jlo,y error plus=jhi]{figures/oracle-ars-data.dat};
		\end{axis}
		\node[font=\small\bfseries] at (230.5pt,108pt) {(b) Joint success};
		\begin{axis}[testBudget,at={(335.5pt,0pt)},width=106pt,
			ymin=-0.012,ymax=0.054,ytick={-0.01,0,0.01,0.02,0.03,0.04,0.05},
			yticklabels={$-0.01$,0,0.01,0.02,0.03,0.04,0.05},
			ylabel={$\Delta$PSNR (dB)}]
			\addplot[black!65,solid,line width=.65pt,no marks,forget plot] coordinates {(.5,0) (5.5,0)};
			\addplot[testFixed,testCI] table[x expr=\thisrow{level}-.14,y=fixed,y error minus=flo,y error plus=fhi]{figures/assignment-gain-data.dat};
			\addplot[testArs,testCI] table[x expr=\thisrow{level}+.14,y=ars,y error minus=alo,y error plus=ahi]{figures/assignment-gain-data.dat};
		\end{axis}
		\node[font=\small\bfseries] at (388.5pt,108pt) {(c) Assignment gain};
	\end{tikzpicture}
	\endgroup
	\caption{\textbf{Five budgets on 200 Open Images crops.} (a) $\alpha$ increases right to left. (b) Success requires fewer bytes than \mbox{VQ + Entropy} within budget. (c) PSNR gain over C-ECVQ at G-ECVQ's length on the same list. Bars show pointwise 95\% image-bootstrap intervals.}
	\label{fig:search-rd}
\end{figure*}
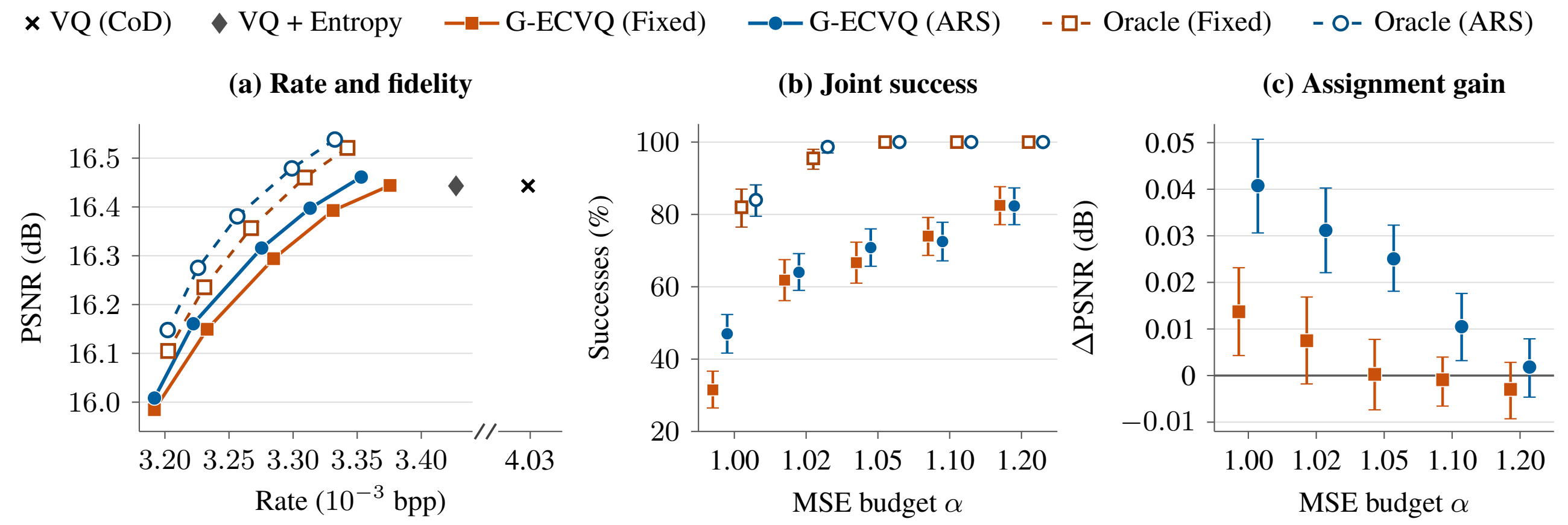

\begin{table*}[!t]
	\centering\small
	\caption{\textbf{Assignment at prescribed lengths.} We save one or three bytes per crop relative to \mbox{VQ + Entropy}. Of the crops in \cref{tab:overall}, $n$ reach the target length on both lists in all three fits. Each row compares the same candidate maps.}
	\label{tab:assignment}
	\setlength{\tabcolsep}{3pt}
	\begin{tabular*}{\linewidth}{@{\extracolsep{\fill}}lcrlrrrrcr@{}}
		\toprule
		\multirow{2}{*}{Dataset} & Saved & \multirow{2}{*}{$n$} & \multirow{2}{*}{List} & \multicolumn{3}{c}{$\Delta$PSNR vs.\ VQ + Entropy (dB)\,$\uparrow$} & \multicolumn{2}{c}{Paired gain (dB)} & Closed\\
		\cmidrule(lr){5-7}\cmidrule(lr){8-9}
		& (bytes) & & & Oracle & C-ECVQ & G-ECVQ & Mean & 95\% CI & (\%)\\
		\midrule
		\multirow{4}{*}{Open Images} & \multirow{2}{*}{1} & \multirow{2}{*}{200} & Fixed & $+0.047$ & $-0.008$ & $\boldsymbol{+0.004}$ & $+0.012$ & $[0.003,0.021]$ & 21.53\\
		 &   &   & ARS & $+0.056$ & $-0.008$ & $\boldsymbol{+0.030}$ & $+0.038$ & $[0.029,0.047]$ & 59.42\\
		\cmidrule(lr){2-10}
		 & \multirow{2}{*}{3} & \multirow{2}{*}{161} & Fixed & $-0.039$ & $-0.094$ & $\boldsymbol{-0.076}$ & $+0.018$ & $[0.004,0.033]$ & 32.21\\
		 &   &   & ARS & $-0.059$ & $-0.085$ & $\boldsymbol{-0.071}$ & $+0.014$ & $[0.008,0.021]$ & 55.70\\
		\midrule
		\multirow{4}{*}{Kodak} & \multirow{2}{*}{1} & \multirow{2}{*}{24} & Fixed & $+0.040$ & $-0.034$ & $\boldsymbol{+0.007}$ & $+0.040$ & $[0.015,0.068]$ & 54.70\\
		 &   &   & ARS & $+0.054$ & $-0.007$ & $\boldsymbol{+0.028}$ & $+0.035$ & $[0.004,0.064]$ & 57.48\\
		\cmidrule(lr){2-10}
		 & \multirow{2}{*}{3} & \multirow{2}{*}{18} & Fixed & $-0.008$ & $-0.071$ & $\boldsymbol{-0.062}$ & $+0.010$ & $[-0.016,0.035]$ & 15.14\\
		 &   &   & ARS & $-0.003$ & $-0.033$ & $\boldsymbol{-0.029}$ & $+0.004$ & $[-0.023,0.026]$ & 13.92\\
		\midrule
		\multirow{4}{*}{CLIC 2020} & \multirow{2}{*}{1} & \multirow{2}{*}{64} & Fixed & $+0.037$ & $-0.011$ & $\boldsymbol{-0.008}$ & $+0.003$ & $[-0.010,0.017]$ & 7.03\\
		 &   &   & ARS & $+0.049$ & $-0.018$ & $\boldsymbol{+0.019}$ & $+0.037$ & $[0.021,0.054]$ & 55.52\\
		\cmidrule(lr){2-10}
		 & \multirow{2}{*}{3} & \multirow{2}{*}{48} & Fixed & $-0.052$ & $-0.105$ & $\boldsymbol{-0.081}$ & $+0.024$ & $[0.004,0.047]$ & 44.62\\
		 &   &   & ARS & $-0.069$ & $-0.101$ & $\boldsymbol{-0.081}$ & $+0.020$ & $[0.007,0.034]$ & 62.20\\
		\bottomrule
	\end{tabular*}
	\par\smallskip
	\begin{minipage}{\linewidth}\small
	\textbf{Note.} Paired gain is G-ECVQ minus C-ECVQ in PSNR. Closed is this gain as a percentage of the oracle gain over C-ECVQ.
	\end{minipage}
\end{table*}

\paragraph{Data.}
We take one $512\times512$ center crop per image. On Open Images \citep{kuznetsova2018open}, we train on 200 crops, calibrate on 64 development crops and test on 200 further crops. We transfer the predictors and calibrated margins to Kodak (24 images) and CLIC 2020 (428) without refitting. For the oracle study, we reconstruct every map on both lists for all Open Images and Kodak test crops and for 64 CLIC crops selected by filename hash before reconstruction (\cref{app:repro,app:transfer}).

\paragraph{Controls.}
We freeze CoD and the entropy model. VQ (CoD) stores four bits per index and \mbox{VQ + Entropy} codes the same indices contextually. All files include a four-byte header.
Fixed and ARS share the same 32 proposals per crop and three fits of the Additive predictor. Both code 27 maps per fit and use the same selection and tie-breaking rules with separately calibrated margins. We fix all non-oracle decisions before test reconstruction.

\paragraph{Distortion and savings.}
For decision $i$, we compute PSNR from the mean MSE $\bar D_{m,i}$ of map $I_m$ over two noise draws shared across methods. We average LPIPS-Alex \citep{zhang2018lpips} over the same draws. At $\alpha=1$ we also report DISTS \citep{ding2022dists} for the cohorts in \cref{tab:overall} (\cref{app:evaluation}). Neither perceptual metric guides selection.

A decision violates the budget if $r_{D,i}=\bar D_{m,i}/\bar D_{0,i}>\alpha$. A \emph{joint success} meets the budget and uses fewer bytes than \mbox{VQ + Entropy} ($b_{m,i}<b_{0,i}$). We average \emph{feasible byte savings} (FBS) over all $n_d$ decisions,
\begin{equation}
 \mathrm{FBS}_\alpha=\frac{1}{n_d}\sum_{i=1}^{n_d}
 [b_{0,i}-b_{m,i}]_+\,\mathbf{1}\{r_{D,i}\leq\alpha\}.
 \label{eq:ars-fbs}
\end{equation}
Violations and fallbacks contribute zero to FBS. Mean file size includes all decisions.

\paragraph{Primary comparison.}
We prespecified the FBS comparison between ARS and Fixed at $\alpha=1$ on Open Images (200 crops, three fits, 600 decisions per policy). For pointwise 95\% intervals, we average fits within each image and resample whole images with methods paired. All other contrasts are secondary, without multiplicity adjustment (\cref{app:evaluation}).

\paragraph{List oracle.}
The oracle minimizes measured MSE at fixed length or selects the shortest feasible file under a budget, breaking ties by MSE. Both optima are specific to the visited maps and the two draws used for selection and evaluation (\cref{app:oracle}).

\subsection{Compression at the original MSE target}\label{sec:independent}
On Open Images, contextual coding reduces mean file size from 132 to 112.300 bytes with identical reconstructions (\cref{tab:overall}). G-ECVQ with ARS saves another 2.423 bytes per crop, reaching 109.877 bytes. Decisions within budget contribute 1.170 bytes and the 34.67\% that exceed it account for the rest. The mean PSNR change from the original indices is uncertain ($+0.0181$~dB, $[-0.0103,0.0466]$).

\begin{table}[!htbp]
	\centering\small
	\caption{\textbf{Fixed versus ARS at $\alpha=1$ on Open Images.} Both policies code 27 maps per crop and predictor fit.}
	\label{tab:search-ablation}
	\setlength{\tabcolsep}{1.8pt}
	\renewcommand{\arraystretch}{1.1}
	\begin{tabular*}{\linewidth}{@{\extracolsep{\fill}}lccccc@{}}
		\toprule
		\multirow{2}{*}{Configuration} & Size\,$\downarrow$ & PSNR\,$\uparrow$ & Viol.\,$\downarrow$ & Joint\,$\uparrow$ & FBS\,$\uparrow$\\
		& (bytes) & (dB) & (\%) & (\%) & (bytes)\\
		\midrule
		No Search & 112.300 & 16.443 & --- & --- & ---\\
		\midrule
		Additive + Fixed & 110.613 & 16.444 & 38.33 & 31.50 & 0.760\\
		Additive + ARS & 109.877 & 16.461 & 34.67 & 47.00 & 1.170\\
		\midrule
		ARS $-$ Fixed & $-0.737$ & $+0.017$ & $-3.67$ & $\boldsymbol{+15.50}$ & $\boldsymbol{+0.410}$\\
		\bottomrule
	\end{tabular*}
	\par\smallskip
	\begin{minipage}{\linewidth}\small
	\textbf{Note.} No Search uses \mbox{VQ + Entropy}. %
	\end{minipage}
\end{table}

\paragraph{Effect of adaptive search.}
Relative to Fixed, ARS saves an additional 0.737 bytes per crop (\cref{tab:search-ablation}). The gain in FBS accounts for \textbf{0.410 bytes} $[0.303,0.520]$ and decisions over budget account for the remaining 0.327 bytes.

Joint success rises from 31.50\% to 47.00\%, while savings per success rise only from 2.413 to 2.489 bytes. A post hoc decomposition attributes 92.7\% of the FBS gain to more frequent successes (\cref{app:fbs-breakdown}).

Both lists offer a shorter feasible file in 458 paired decisions. ARS selects such a file in 260 cases and Fixed in 186 (\cref{app:oracle}). The available maps and lengths can still differ between lists.

\paragraph{Transfer without refitting.}
ARS improves FBS over Fixed by 0.667 bytes $[0.347,0.986]$ on Kodak and 0.540 $[0.427,0.656]$ on all 428 CLIC crops. Violation rates are 29.17\% and 33.33\%, respectively. On the 64-crop CLIC subset in \cref{tab:overall}, the gain is 0.422 bytes $[0.188,0.677]$ with 34.38\% violations (\cref{tab:fixed-strict-transfer,tab:transfer}).

\paragraph{Quality at the chosen length.}
On each ARS list, we match C-ECVQ to the file length chosen by G-ECVQ. G-ECVQ gains 0.0408~dB on Open Images, 0.0405~dB on Kodak and 0.0423~dB on the CLIC subset. All three PSNR intervals favor G-ECVQ, while those for LPIPS and DISTS include zero. On Open Images, 65 of the 157 crops with higher PSNR have worse DISTS. \Cref{fig:assignment-examples} shows sample reconstructions.

\subsection{Generative versus Euclidean assignment}\label{sec:matched}
To isolate the assignment rule, we prescribe savings of one or three bytes per crop relative to \mbox{VQ + Entropy} (\cref{tab:assignment}). On each list at that length, C-ECVQ minimizes feature error, G-ECVQ minimizes predicted relative MSE change and the oracle minimizes measured MSE (\cref{eq:matched-assignment}). We include decisions with only one available map.

\begin{table*}[!t]
	\centering\small
	\caption{\textbf{Loss ablation for the Additive predictor on 64 Open Images development crops (Fixed lists).} Checkmarks identify the losses used in the final 32 updates after 96 updates on single edits.}
	\label{tab:split-ablation}
	\setlength{\tabcolsep}{2.0pt}
	\begin{tabular*}{\linewidth}{@{\extracolsep{\fill}}lcccccccccc@{}}
		\toprule
		\multirow{2}{*}{Predictor} & \multicolumn{3}{c}{Training losses} & List MAE & \multicolumn{2}{c}{$\Delta$PSNR (dB)\,$\uparrow$} & \multicolumn{4}{c}{MSE budget $\alpha=1$}\\
		\cmidrule(lr){2-4}\cmidrule(lr){6-7}\cmidrule(lr){8-11}
		& Single & Map & Transition & (pp)\,$\downarrow$ & 1 B & 3 B & $\Delta$PSNR (dB)\,$\uparrow$ & Viol. (\%)\,$\downarrow$ & Joint (\%)\,$\uparrow$ & FBS (B)\,$\uparrow$\\
		\midrule
		Variant 1 & $\checkmark$ & --- & --- & 3.370 & $+0.0181$ & $-0.0332$ & $-0.0119$ & 22.92 & 21.35 & 0.745\\
		Variant 2 & $\checkmark$ & $\checkmark$ & --- & \textbf{3.280} & $+0.0213$ & $-0.0308$ & $+0.0318$ & 21.88 & \textbf{42.71} & 0.922\\
		Variant 3 & $\checkmark$ & --- & $\checkmark$ & 3.339 & $+0.0200$ & $-0.0356$ & $+0.0008$ & 21.35 & 26.56 & 0.792\\
		Variant 4 & --- & $\checkmark$ & $\checkmark$ & 3.302 & ${+0.0204}$ & ${-0.0307}$ & $+0.0327$ & \textbf{19.79} & 40.10 & 0.828\\
		\midrule
		\textbf{G-ECVQ} & $\checkmark$ & $\checkmark$ & $\checkmark$ & 3.286 & $\boldsymbol{+0.0207}$ & $\boldsymbol{-0.0306}$ & $\boldsymbol{+0.0331}$ & 20.31 & \textbf{42.71} & \textbf{0.990}\\
		\bottomrule
	\end{tabular*}
	\par\smallskip
	\begin{minipage}{\linewidth}\small
		\textbf{Note.} List MAE (percentage points of baseline MSE) uses one draw per edited map, 26 maps per crop. Other metrics use two draws per decision. Savings and $\Delta$PSNR are relative to \mbox{VQ + Entropy}.
	\end{minipage}
\end{table*}

\paragraph{One byte saved.}
All 200 Open Images crops qualify. On Fixed lists, G-ECVQ's 0.012~dB gain $[0.003,0.021]$ over C-ECVQ isolates ranking because the predictor does not construct the list. On ARS lists, G-ECVQ gains \textbf{0.038~dB} $[0.029,0.047]$, closing 59.42\% of the PSNR gap from C-ECVQ to the list oracle. Relative to the original indices, G-ECVQ gains 0.030~dB $[0.019,0.042]$ on ARS lists.

\paragraph{Quantization--reconstruction mismatch.}
At this length, G-ECVQ with ARS selects 488 distinct image--map pairs. Feature error rises at every edited site in 477 pairs, yet 301 of them across 155 images reduce mean reconstruction MSE. In these cases residual compensation outweighs the shift energy ($-B>A$ in the two-draw version of \cref{eq:exact}). These counts describe selected maps and cannot establish how often such reversals occur among arbitrary edits (\cref{fig:geometry,app:scatter}).

\paragraph{Three bytes saved.}
Only 161 Open Images crops qualify. On ARS lists, G-ECVQ gains 0.014~dB $[0.008,0.021]$ over C-ECVQ, but even the oracle falls below the mean PSNR of the original indices. At this length, ARS offers multiple maps in only 256 of 483 decisions. Fixed offers alternatives in 474 decisions and its oracle achieves higher mean PSNR (\cref{app:oracle}).

\paragraph{Transfer.}
At one byte saved on ARS lists, G-ECVQ closes 57.48\% of the PSNR gap between C-ECVQ and the oracle on Kodak and 55.52\% on the CLIC subset. Across all 428 CLIC crops, G-ECVQ improves PSNR over C-ECVQ by 0.0373~dB. At three bytes, the gain persists on the 325 eligible CLIC crops ($+0.0207$~dB), while the interval on the 18 eligible Kodak crops includes zero ($+0.0042$~dB, $[-0.0231,0.0263]$, \cref{tab:transfer}).

\subsection{Rate--distortion control and budget reliability}\label{sec:budget-results}
When each policy chooses the file length, relaxing the budget trades reconstruction quality for shorter files. As $\alpha$ rises from 1.00 to 1.20 on Open Images, mean ARS file size falls from 109.877 to 104.590 bytes and PSNR drops by 0.453~dB. Joint success rises from 47.00\% to 82.33\% (\cref{fig:search-rd}, panels a and b).

\paragraph{Gains at looser budgets.}
The paired intervals for the FBS gain of ARS over Fixed stay above zero through $\alpha=1.05$ on Open Images and Kodak and through $1.10$ on all 428 CLIC crops. At $1.20$ all three intervals include zero (\cref{tab:search-effects,tab:transfer-rd}). On Open Images, ARS then selects files only 0.045 bytes above the list minimum on average (\cref{app:risk}).

On Open Images, we match C-ECVQ to G-ECVQ's chosen length on each ARS list. The PSNR gain over C-ECVQ falls from 0.0408~dB at $\alpha=1$ to 0.0018~dB $[-0.0046,0.0079]$ at $\alpha=1.20$. The intervals favor G-ECVQ at the first four budgets (\cref{fig:search-rd}c, \cref{tab:ars-matched}).

\paragraph{Frequency and severity of violations.}
At $\alpha=1$, ARS lowers mean relative MSE by 0.253\% on Open Images, yet 208 of 600 decisions exceed the target. Compared with Fixed, the change in violation rate is uncertain ($-3.67$ percentage points, $[-8.33,0.83]$). Mean excess $100[r_D-\alpha]_+$ over all decisions rises by 0.296 points $[0.107,0.491]$. Only at $\alpha=1.20$ does the observed ARS violation rate (17.67\%) fall below the 20\% calibration target. Its interval still includes 20\% (\cref{tab:search-effects,app:risk}).

\paragraph{Choosing the length versus reranking.}
At $\alpha=1$, 143 of the 208 violations require a longer file on the same list. A smaller saving remains possible in 89 cases and the other 54 require the original entropy-coded length. Reranking by measured MSE at the chosen length raises FBS from 1.170 to 1.328 bytes per crop. Allowing the oracle to choose the length as well yields 3.098 bytes. Thus reranking alone closes \textbf{8.21\%} $[5.01\%,11.92\%]$ of the FBS gap from G-ECVQ to the budget oracle on Open Images, 5.88\% on Kodak and 6.28\% on the CLIC subset (\cref{app:oracle,app:transfer}).

The gains in \cref{tab:assignment} concern ranking at a prescribed length. Even perfect ranking cannot repair a length choice that leaves no feasible map.

\subsection{Design choices and ablations}\label{sec:predictor-study}
We use the 64 Open Images development crops for these ablations.

\paragraph{Supervision for joint edits.}
On Fixed lists at $\alpha=1$, adding map and transition supervision to the single-edit loss raises joint success from 21.35\% to 42.71\% and FBS from 0.745 to 0.990 bytes per crop (\cref{tab:split-ablation}, Variant 1 to G-ECVQ). Adding the map loss to Variant 3 improves joint success by 16.15 percentage points $[9.38,23.44]$ and PSNR by 0.0323~dB.

Variant 4 includes single edits in its map and transition losses. Restoring the single-edit loss raises FBS by 0.161~bytes. Variant 2 has the lowest list MAE and matches the full model on joint success. Adding transition supervision to this variant gives an uncertain FBS gain of 0.068~bytes $[-0.021,0.177]$ (\cref{app:controls}).

\paragraph{Additive and pairwise scores.}
The Gram term $2\langle h_A,h_B\rangle$ omits the effect of nonadditive output shifts (\cref{eq:cross-finite}). On training crops it predicts interactions less accurately than a zero estimate. Joint Pairs learns pair coefficients from data. On development crops, it slightly reduces MAE on Fixed lists but gives no consistent FBS gain under either policy (\cref{app:controls}). We therefore retain the additive score.

\paragraph{Edit cap.}
To study the cap without predictor error, we use the same 32 proposals to build a Fixed list for each cap. We choose the shortest file meeting the measured MSE budget on one noise draw and evaluate it on another. At $\alpha=1.20$, raising the cap from 8 to 32 cuts mean length from 110.375 to 106.109 bytes and raises violations from 1 to 9 of 64 crops. The cap changes both the allowed edit count and the maps available for selection (\cref{tab:expand}).

\subsection{Computational cost and limitations}\label{sec:cost}
On Open Images, G-ECVQ with ARS takes 1.112~s per crop for all five budgets with one predictor fit. ARS scores 27 maps, but screening by estimated file length leaves an average of 8.34 to encode. Arithmetic coding accounts for 1.013~s (91.1\%) of the total. \mbox{VQ + Entropy} takes 0.428~s to encode the original map (\cref{tab:encoding-time}).

Our results cover one frozen codec and one crop size. The two noise draws disagree on ARS feasibility in 151 of 600 Open Images decisions at $\alpha=1$. At one byte saved, evaluating the ARS oracle on a different draw reduces its lead over G-ECVQ from 0.026 to 0.008~dB (\cref{tab:oracle-noise}).

\section{Conclusion}
Generative geometry explains how an index edit can increase feature error yet lower expected MSE. Under shared noise, the reduction in MSE depends on how well the reconstruction shift compensates for the original residual. Linearizing the decoder shows how this residual shifts the quantization center. G-ECVQ uses predicted MSE changes and contextual coding costs to guide ARS without trial decoding.

Across all three datasets, G-ECVQ improves mean PSNR over C-ECVQ at one byte below the entropy-coded baseline. At the original MSE target, ARS improves feasible byte savings over fixed lists, mainly through more frequent joint successes. On Open Images, however, correcting most ARS violations requires a longer file on the same list. The oracle results therefore point to greater scope for improvement in length selection under decoder noise than in reranking alone.

\clearpage
\appendix
\onecolumn

\section{Local geometry and finite index edits}\label{app:derivation}

\paragraph{Choice of coupling.}
The norm in \cref{eq:phi} gives a pseudometric on code tensors. Two tensors have distance zero if their outputs agree almost surely under the same noise. With Euclidean ground cost, the output laws satisfy $W_2^2(P_p,P_q)/n\le d_{\rm gen}^2(p,q)$, since shared noise gives one admissible coupling. For a uniform random sign $s$, the outputs $s$ and $-s$ have identical laws but paired distance two. The two terms in \cref{eq:exact} can depend on the coupling. Their sum depends only on the output laws and the source.

\paragraph{Proof of \cref{prop:center}.}
For $w\in\ker M_G$, $\E\|J_s w\|^2/n=w^\top M_G w=0$, so $J_s w=0$ almost surely and $w^\top b_G=0$. By symmetry, $b_G\in(\ker M_G)^\perp=\operatorname{range}(M_G)$. Hence $M_G\delta_\star=-b_G$. Expanding \cref{eq:centered} gives $2b_G^\top\delta+\delta^\top M_G\delta$. All minimizers lie in $\delta_\star+\ker M_G$, and $\delta_\star\perp\ker M_G$ gives the unique minimum-norm shift. \hfill$\square$

\paragraph{Local approximation and budget.}
For the continuous decoder, mean-square differentiability gives $h=J\delta+\epsilon$ with $\|\epsilon\|_{\mathcal H}=o(\|\delta\|)$. Squaring yields the local expansion of $d_{\rm gen}^2$. The full distortion also contains $2\langle r,\epsilon\rangle$, which can contribute at second order even for a smooth decoder. Completing the square for the linearized output gives
\begin{equation}
 \frac1n\E_s\|r_s+J_s\delta\|^2
 =\underbrace{D_0-b_G^\top M_G^\dagger b_G}_{D_\perp}
   +\|q_0+\delta-z_G\|_{M_G}^2,\qquad
 D_\perp=\frac1n\E_s\|r_s+J_s\delta_\star\|^2\geq 0 .
 \label{eq:irreducible-local}
\end{equation}
The residual floor $D_\perp$ applies only to the linearized model. Subtract the value at $\delta=0$ to obtain \cref{eq:center-budget}. Scaling the initial squared distance to $z_G$ alone by $\alpha$ would omit $(\alpha-1)D_\perp$.

For a finite shift with $D_0>0$ and $h\ne0$, $\|r+th\|^2=D_0(1-c_h^2)+\|h\|^2(t-c_h/a_h)^2$. The discrete edit fixes $t=1$. Solving $(a_h-c_h)^2\le c_h^2+\alpha-1$ gives a nonpositive lower endpoint for $\alpha\ge1$, leaving the upper bound in \cref{eq:region}.

\begin{proposition}[Finite-edit error of the local model]\label{prop:criterion}
For a continuous extension, take $u=\|r+J\delta\|$ and $v=\|h-J\delta\|$ in $\mathcal H$. Then
\[
  |\Delta\DG-\Delta\DG^{\rm GN}|\le 2uv+v^2.
\]
Thus $\Delta\DG^{\rm GN}<-2uv-v^2$ suffices for a strict MSE improvement under this extension.
\end{proposition}
\begin{proof}
Expand $\|r+J\delta+\epsilon\|^2$ and apply Cauchy--Schwarz to $2\langle r+J\delta,\epsilon\rangle$. Both sides refer to the same output convention. The encoder has no access to $v$.
\end{proof}

\paragraph{Marginal distortion after earlier edits.}
Let $h_m=\Phi(q(I_m))-\Phi(q_0)$ and $Y_m=\DG(I_m;x)-D_0$. At mask $m$, the residual is $r_m=r+h_m$. For a move to $m'=m+\Delta m$, let $h_{\Delta m\mid m}=h_{m'}-h_m$. Applying \cref{eq:exact} at the current map gives
\begin{equation}
 Y_{m'}-Y_m=\|h_{\Delta m\mid m}\|^2+
 2\langle r_m,h_{\Delta m\mid m}\rangle.
 \label{eq:dynamic-true}
\end{equation}
In \cref{eq:dynamic-true}, both the residual and the output shift can depend on $m$. An action can improve one map and harm another.

\paragraph{Joint shifts from individual edits.}
For each action $i$ let $h_i$ be its output shift in isolation. Set $C_{ij}=\langle h_i,h_j\rangle$ and $c_i=\langle r,h_i\rangle$. These quantities are defined even for rounded outputs. For a linearized decoder with code changes stacked as columns of $E$, they reduce to $C=E^\top M_G E$ and $c=E^\top b_G$.

\begin{proposition}[Finite-edit geometry]\label{prop:finite}
Let $\rho_m=h_m-\sum_a m_a h_a$ be the departure of the joint shift from additivity. Define $P(m)=2c^\top m+m^\top C m$. Then
\begin{equation}
 \begin{bmatrix}D_0&c^\top\\c&C\end{bmatrix}\succeq 0,\quad
 |\Delta\DG(m)-P(m)|\le 2u_m v_m+v_m^2,
 \label{eq:finite}
\end{equation}
where $u_m^2=D_0+P(m)$ and $v_m^2=\langle\rho_m,\rho_m\rangle$. Here $\Delta\DG(m)=Y_m$. The score is exact for each single edit.
\end{proposition}
\begin{proof}
The block matrix is the Gram matrix of $r,h_1,\ldots,h_N$. The vector $r+\sum_i m_i h_i$ has squared norm $D_0+P(m)$. Adding $\rho_m$ and applying the same bound as in \cref{prop:criterion} proves the claim. A singleton has $\rho_m=0$.
\end{proof}

\clearpage
\subsection{Empirical analysis of the geometric feasible region}\label{sec:expand}
The boundary in \cref{eq:region} describes feasibility under the noise distribution used to evaluate MSE. We examine how often a map selected on one draw remains feasible on a second draw. Using measured MSE for selection removes prediction error from this comparison.

\paragraph{Paired evaluation.}
For each of 64 development crops, we use the same 32 proposals across edit caps $K$. The Fixed policy constructs a list of 27 maps per cap (\cref{app:expand}). For each budget $\alpha$, we select the shortest feasible file on draw 2025, breaking ties by MSE, edit count and mask ID. We then decode the selected map on draw 2026 without changing the indices. On each draw, the original and selected maps share the same noise, and the original reconstruction provides that draw's baseline $D_0$.

\begin{figure}[H]
\centering
\begingroup
\pgfplotsset{
  regionAxes/.style={scale only axis,anchor=south west,width=183pt,height=106pt,
    xmin=-.12,xmax=.52,ymin=0,ymax=1.24,axis lines*=left,axis on top,
    xtick={-.1,0,.1,.2,.3,.4,.5},ytick={0,.2,...,1.2},
    tick align=outside,major tick length=2pt,axis line style={black!65,thin},
    tick style={black!65,thin},tick label style={font=\footnotesize},
    label style={font=\small},title style={font=\small\bfseries},
    xlabel={Alignment $c_h$},ylabel={Relative magnitude $a_h$}},
  regionCurve/.style={domain=-.12:.52,samples=90,no marks,forget plot}}
\begin{tikzpicture}
\begin{axis}[regionAxes,at={(0,0)},title={(a) Feasible shifts by MSE budget},
  legend style={at={(.02,.98)},anchor=north west,draw=none,font=\footnotesize,
    inner sep=2pt,row sep=2pt},legend cell align=left]
\addplot[regionCurve,draw=none,fill=black!6] {x+sqrt(x*x+0.20)} \closedcycle;
\addplot[regionCurve,draw=none,fill=rdGreen!11] {x+sqrt(x*x+0.05)} \closedcycle;
\fill[rdBlue!12] (axis cs:0,0)--(axis cs:.52,1.04)--(axis cs:.52,0)--cycle;
\draw[black!40,thin,dashed] (axis cs:0,0)--(axis cs:0,1.24);
\addplot[regionCurve,black!75,thick,densely dotted] {x+sqrt(x*x+0.20)};
\addplot[regionCurve,rdGreen,thick,dashed] {x+sqrt(x*x+0.05)};
\draw[rdBlue,thick] (axis cs:0,0)--(axis cs:.52,1.04);
\addlegendimage{black!75,thick,densely dotted,no marks}
\addlegendentry{$\alpha=1.20$}
\addlegendimage{rdGreen,thick,dashed,no marks}
\addlegendentry{$\alpha=1.05$}
\addlegendimage{rdBlue,thick,no marks}
\addlegendentry{$\alpha=1.00$}
\end{axis}
\begin{axis}[regionAxes,at={(235pt,0pt)},title={(b) Development images at $\alpha=1$},
  legend style={at={(.02,.98)},anchor=north west,draw=none,font=\footnotesize,
    inner sep=2pt,row sep=2pt},legend cell align=left]
\fill[rdBlue!12] (axis cs:0,0)--(axis cs:.52,1.04)--(axis cs:.52,0)--cycle;
\draw[black!40,thin,dashed] (axis cs:0,0)--(axis cs:0,1.24);
\draw[rdBlue,thick] (axis cs:0,0)--(axis cs:.52,1.04);
\node[font=\footnotesize,text=rdBlue,anchor=south east] at (axis cs:.44,.94) {$a_h=2c_h$};
\addplot[only marks,mark=*,mark size=1.8pt,color=rdBlue] table[x=cosine,y=amplitude]{figures/within-region.dat};
\addlegendentry{Within budget (36)}
\addplot[only marks,mark=square,mark size=1.8pt,line width=.75pt,color=rdOrange] table[x=cosine,y=amplitude]{figures/outside-region.dat};
\addlegendentry{Over budget (26)}
\end{axis}
\end{tikzpicture}
\endgroup
\caption{\textbf{Geometric feasibility.} (a) Maximum relative magnitude at each alignment for three MSE budgets. (b) Nonzero shifts on draw 2026 for $K=32$ and $\alpha=1$. The shaded region satisfies $a_h\le 2c_h$.}
\label{fig:feasible}
\end{figure}
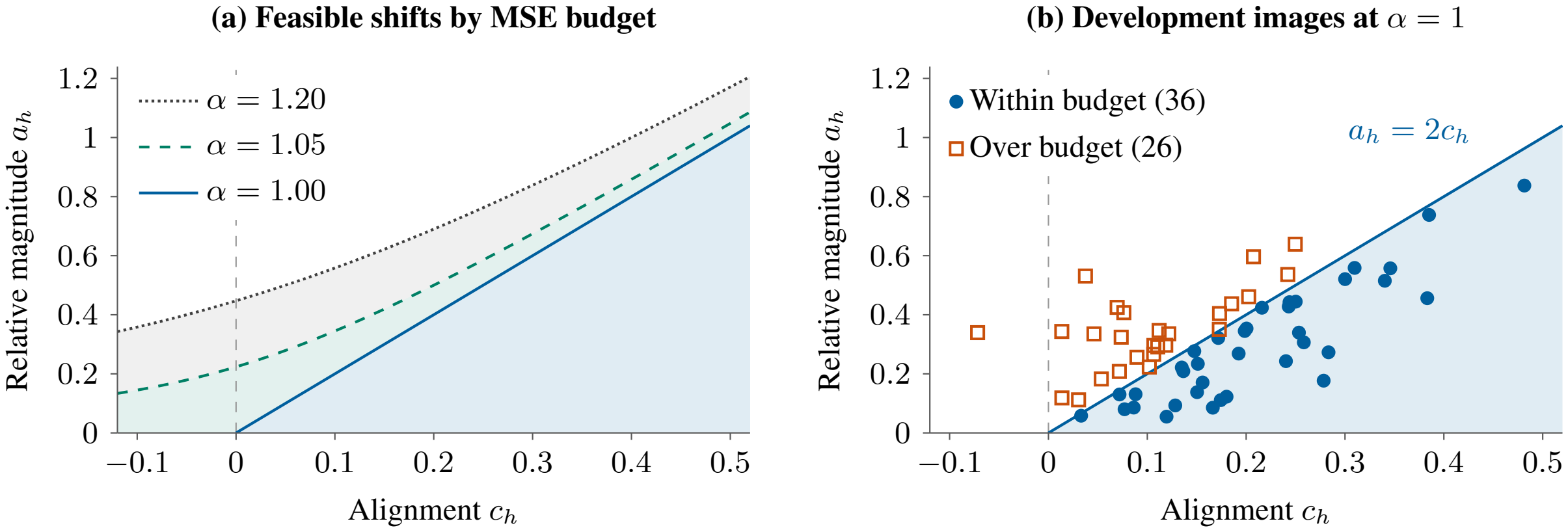

At $K=32$ and $\alpha=1$, 36 of the 62 nonzero shifts fall inside the feasible region on the second draw (\cref{fig:feasible}). The two unchanged outputs also meet the budget. Of the 26 violations, 25 have positive alignment but exceed the magnitude bound $a_h\le 2c_h$.

\paragraph{Edit caps and MSE budgets.}
\Cref{tab:expand} reports the length of the selected files and the number of violations on the second draw. The cap limits the number of active edits in each map, while the budget determines which maps qualify for selection on the first draw.
\begin{table}[H]
\centering\small
\caption{\textbf{Edit cap and feasibility across draws.} Mean file length (bytes) and violations on draw 2026 out of 64 crops. \mbox{VQ + Entropy} averages 113.781 bytes.}
\label{tab:expand}
\setlength{\tabcolsep}{2.5pt}
\begin{tabular*}{\linewidth}{@{\extracolsep{\fill}}rrrrrrrrrrr@{}}
\toprule
& \multicolumn{2}{c}{$\alpha=1.00$} & \multicolumn{2}{c}{$1.02$} & \multicolumn{2}{c}{$1.05$} & \multicolumn{2}{c}{$1.10$} & \multicolumn{2}{c}{$1.20$}\\
\cmidrule(lr){2-3}\cmidrule(lr){4-5}\cmidrule(lr){6-7}\cmidrule(lr){8-9}\cmidrule(lr){10-11}
$K$ & Bytes & Viol. & Bytes & Viol. & Bytes & Viol. & Bytes & Viol. & Bytes & Viol.\\
\midrule
8 & 111.312 & 24 & 110.750 & 21 & 110.547 & 9 & 110.391 & 2 & 110.375 & 1\\
16 & 110.344 & 27 & 109.703 & 28 & 109.078 & 16 & 108.656 & 9 & 108.484 & 0\\
24 & 109.703 & 26 & 108.859 & 27 & 108.062 & 22 & 107.469 & 15 & 106.969 & 2\\
32 & 109.531 & 26 & 108.594 & 33 & 107.703 & 24 & 106.844 & 20 & 106.109 & 9\\
\bottomrule
\end{tabular*}
\end{table}
At $\alpha=1.20$, increasing $K$ from 24 to 32 saves another 0.860 bytes per crop on average, with violations rising from two to nine. The lists differ across caps, so this comparison measures the effect of changing the list as a whole.

\clearpage
\section{G-ECVQ implementation details}\label{app:repro}
\begingroup
\setlength{\parskip}{3pt}
\setlength{\intextsep}{5pt}
\setlength{\abovedisplayskip}{5pt}
\setlength{\belowdisplayskip}{5pt}
\captionsetup{skip=4pt}
\paragraph{Codec and file format.}
If the shorter side is below 512 pixels, we enlarge it to 512 by bicubic interpolation, preserving the aspect ratio. We take a central $512\times512$ RGB crop and run CoD under BF16 autocast. The entropy Transformer (316,432 parameters) has four blocks of width 96, four heads per block and feedforward width 192. We standardize each channel across the 16 codewords, flooring its standard deviation at $10^{-4}$. At each site, learned row and column embeddings augment the projected preceding codeword or a learned start token at the first site. We train on 25,128 images for 100 epochs using cross-entropy and AdamW (learning rate $3\cdot10^{-4}$, weight decay $10^{-4}$, gradient norm clipped at one).

Our 32-bit arithmetic coder \citep{witten1987arithmetic} visits indices in raster order. For symbol probabilities $p_j$, it assigns $1+\lfloor(65536-16)p_j\rfloor$ counts per symbol, then gives one extra count to each of the most probable symbols until the total reaches 65,536. Ties favor smaller indices. The file length $B_\phi$ in bytes includes termination, padding and a header with two little-endian 16-bit dimensions. The decoder needs no edit list or budget.

\subsection{From individual edits to candidate maps}\label{app:expand}
\paragraph{Rate and feature error.}
For a copy $a=(t,j)$, let $I^a$ replace only $i_t$ by $j$. The terms before $t$ cancel in \cref{eq:rate}, giving the estimated rate change in bits
\begin{equation}
 \Delta R_\phi(a\mid I)=R_\phi(I^a)-R_\phi(I)
 =\sum_{u=t}^L\log_2\frac{p_\phi(i_u\mid I_{<u})}{p_\phi(i_u^a\mid I^a_{<u})}.
 \label{eq:context}
\end{equation}
We estimate the saving of one edit by $g(a)=-\Delta R_\phi(a\mid I_0)$. Later probabilities depend on the edited prefix, so individual savings need not add. For original index $i_t^0$, the feature error changes by
\begin{equation}
 Q_t(k)=\|z_t-e_k\|^2,\qquad \Delta Q_a=Q_t(j)-Q_t(i_t^0).
 \label{eq:feature-penalty}
\end{equation}
These signed changes add exactly for edits at distinct sites.

\paragraph{Proposal order.}
Visit the 480 grid edges in raster order, right before down. Let $\rho$ be the 60th smallest of the 120 pairwise Euclidean codeword distances. Keep edges with distinct indices and codeword distance at most $0.75\rho$. Enumerate copies into the first endpoint for all retained edges, then reverse the direction. Process $g(a)>0$ before $g(a)\le0$. Within each group, sort by decreasing
\begin{equation}
 s_a=g(a)-0.02[\Delta Q_a]_+,
 \label{eq:action-ranking}
\end{equation}
breaking ties by enumeration order. Accept each copy that shares neither endpoint with an earlier accepted copy. Stop at 32 or send the entropy-coded original if the list runs out. For retained actions $a_i$, write $g_i=g(a_i)$ and $\mathrm{ID}(m)=\sum_{i=1}^{32}2^{i-1}m_i$. We clip negative $\Delta Q_a$ only in ranking penalties. C-ECVQ uses $\DV(I_m)-\DV(I_0)=\sum_i m_i\Delta Q_{a_i}$.

\paragraph{Predictor inputs.}
Let $\sigma^2$ be the median squared feature difference over grid edges, floored at $10^{-12}$. For the four-connected neighborhood $\mathcal N(t)$, the change in local smoothness cost is
\[
 w_{tu}=\exp\bigl(-\|z_t-z_u\|^2/(2\sigma^2)\bigr),\qquad
 \Delta S_a=\sum_{u\in\mathcal N(t)} w_{tu}
 \bigl(\|e_j-e_{i_u^0}\|^2-\|e_{i_t^0}-e_{i_u^0}\|^2\bigr).
\]
Each action uses two 128-vectors, $e_j-e_{i_t^0}$ and $z_t-e_{i_t^0}$, plus eleven scalars. These are row and column scaled to $[-1,1]$, $-g(a)/5$, $Q_t(i_t^0)/128$, $Q_t(j)/128$, $\Delta Q_a/128$, $\|e_j-e_{i_t^0}\|^2/128$, $\Delta S_a/256$, the mean incident affinity $w_t$, and the grid means of $Q_t(i_t^0)/128$ and $w_t$. We project the 267 inputs to width 48, prepend a learned token and apply two pre-normalized Transformer blocks (four heads, feedforward width 96, GELU, no dropout). Layer normalization and a shared linear readout give one $d_i$ per action.

\paragraph{Fixed List.}
A prefix of length $k$ activates the first $k$ actions in proposal order. Start with the empty mask, the first eight single edits and prefixes of lengths 2 through 8. Add seven prefixes of lengths $10,12,16,20,24,28,32$. To obtain four alternatives, rank actions by decreasing $g_i-\gamma[\Delta Q_{a_i}]_+$ for $\gamma=0$, then $0.10$, breaking ties by proposal order. For each ranking and size (four, then eight), consider the top subset and its one-swap neighbors. Add the unseen mask with the largest summed score, breaking ties by smallest ID. This gives 27 masks without using $d_i$.

For training and \cref{tab:expand}, the seven long prefixes have lengths 10 through 16 for $K=16$ and $10,12,14,16,18,20,24$ for $K=24$. At $K=8$, replace them with blocks 9--16, 17--24 and 25--32 and use sizes two, four, six and eight for each ranking.

\clearpage
\subsection{Training the Additive predictor}\label{app:split-study}
\paragraph{Supervision.}
We order each pool by hashed image ID, taking 200 of 800 training images and 64 of 814 eligible images from the entropy model's validation set for development. The sets share no IDs or exact crops. For training, the union of all four Fixed lists (\cref{app:expand}) and all prefixes gives 51 maps per crop including $I_0$. All maps of crop $i$ use decoder seeds $240000+2i$ and $240001+2i$, starting at $i=0$.

Only the first eight actions have individual labels. Their one-edit masks form $\mathcal S$. Let $\mathcal M$ contain all measured nonempty masks and $\mathcal E$ all directed additions, removals and swaps between measured masks, including moves to and from the empty mask. This gives 1,600 single edits and 31,238 transitions across 200 crops.

For mean MSE $\bar D_m$ over the two draws, let $\varepsilon_m=\hat y_m-100(\bar D_m/\bar D_0-1)$ in percentage points. With smooth L1 loss $\ell$ (unit transition point) and edit count $|m|$, the per-crop objective is
\begin{equation}
 L_{\rm edits}=\underset{m\in\mathcal S}{\mathrm{mean}}\ \ell(\varepsilon_m)
 +\underset{m\in\mathcal M}{\mathrm{mean}}\ \ell\left(\frac{\varepsilon_m}{\sqrt{|m|}}\right)
 +\underset{(m,n)\in\mathcal E}{\mathrm{mean}}\ \ell(\varepsilon_n-\varepsilon_m).
 \label{eq:edits-loss}
\end{equation}
The map term includes single edits. Transitions also supervise edits never measured alone. We omit the pair loss in \cref{app:controls} because it is constant when Additive fixes the pair coefficients at zero.

We train on the first term for 96 updates and all three for 32 more with the same AdamW state (learning rate $0.0004$, weight decay $0.01$, gradient norm clip 1, batch size 25). We evaluate the final weights for seeds 71, 72 and 73.

\subsection{Adaptive search, calibration and selection}\label{app:algorithms}
ARS orders actions once by increasing $(\mathbf1\{g_i\le0\},d_i,-g_i,i)$. Add scans inactive actions in this order. Remove scans active actions in reverse. Swap tries each removal in turn, scanning the parent's inactive actions for each. Each round uses a reference $t$ (percentage points) only to rank parents.
\begin{algorithm}[H]
\small
\caption{ARS with one candidate list for all five budgets}\label{alg:ars}
\begin{algorithmic}[1]
\REQUIRE Original map $I_0$, 32 compatible actions, estimated bit savings $g$, predicted costs $d$, margins $\tau_\alpha$.
\STATE Initialize $\mathcal L$ with prefixes of lengths $0,1,2,4,8,12,16,24,32$. Set $\hat y_m=d^\top m$ for each.
\FOR{$t$ in $(0,0,2,5,10,20)$}
  \STATE Sort a copy $\mathcal P$ of $\mathcal L$ by increasing $([\hat y_m-t]_+,-g^\top m,\hat y_m,|m|,\mathrm{ID}(m))$.
  \FOR{each move in (add, remove, swap)}
    \STATE Find the first $m$ in $\mathcal P$ with an unseen neighbor of this type. Take its first such neighbor $m'$.
    \STATE Set $\hat y_{m'}=\hat y_m+d^\top(m'-m)$ and insert $m'$ into $\mathcal L$ immediately.
  \ENDFOR
\ENDFOR
\STATE Arithmetic-code each $I_m$ for $m\in\mathcal L$ once. Store its file and byte length $B_\phi(I_m)$.
\FOR{each budget $\alpha$}
  \STATE Set $\mathcal F_\alpha=\{0\}\cup\{m\in\mathcal L:\hat y_m+\tau_\alpha\le100(\alpha-1)\}$.
  \STATE Choose $m_\alpha^\star\in\mathcal F_\alpha$ minimizing $(B_\phi(I_m),\hat y_m,|m|,\mathrm{ID}(m))$ lexicographically.
\ENDFOR
\STATE \textbf{return} the selected files for all five budgets.
\end{algorithmic}
\end{algorithm}
New masks become eligible parents in the next round. The empty mask allows 32 additions, the full mask 32 removals and the 16-edit prefix 256 swaps. At most 26 masks have been seen before a move, so all $9+6\times3=27$ masks are distinct. Fixed uses the same file selection rule.

\paragraph{Calibration.}
For each policy, fit and budget, we rerun selection on 64 development crops (noise seed 2025) at margins from 0 to 50 percentage points in steps of 0.1. We take the smallest margin with at most 12 violations or keep all originals if none qualifies. Eligible sets need not be nested across budgets.
\begin{table}[H]
\centering\small
\caption{\textbf{Safety margins $\tau_\alpha$ in percentage points of relative MSE.}}
\label{tab:calibration-margins}
\begin{tabular*}{\linewidth}{@{\extracolsep{\fill}}l*{10}{c}@{}}
\toprule
\multirow{2}{*}{Training seed} & \multicolumn{5}{c}{Fixed List, budget $\alpha$} & \multicolumn{5}{c}{ARS, budget $\alpha$}\\
\cmidrule(lr){2-6}\cmidrule(lr){7-11}
 & 1.00 & 1.02 & 1.05 & 1.10 & 1.20 & 1.00 & 1.02 & 1.05 & 1.10 & 1.20\\
\midrule
71 & 0.0 & 0.4 & 1.5 & 1.9 & 0.0 & 0.3 & 0.3 & 1.8 & 0.0 & 0.0\\
72 & 0.0 & 0.7 & 0.0 & 0.0 & 0.0 & 0.2 & 0.3 & 0.0 & 0.0 & 0.0\\
73 & 0.6 & 1.1 & 2.7 & 5.1 & 0.0 & 1.4 & 2.0 & 3.3 & 5.4 & 0.0\\
\bottomrule
\end{tabular*}
\par\smallskip
\begin{minipage}{\linewidth}\small
\textbf{Note.} A zero margin met the target without adjustment. The same margins apply to all three test datasets.
\end{minipage}
\end{table}

\clearpage
\subsection{Test protocol and uncertainty estimates}\label{app:evaluation}
\paragraph{Test crops and decoder noise.}
We sort Open Images candidates by salted SHA-256 hash of image ID and exclude ID, JPEG or crop matches with 26,790 earlier images or prior selections. Near duplicates and overlap with pretraining data remain possible. All 200 crops admit 32 edits. We fix lists, margins and non-oracle decisions before reconstruction. All 12,784 distinct files decode to the intended indices.

We decode all maps of crop $i$ (zero-based) with seeds $28\,000\,000+2i$ and $28\,000\,001+2i$ (25 steps, guidance scale 3). \Cref{app:transfer} gives the Kodak and CLIC 2020 protocols.

\paragraph{Image quality.}
We average MSE on quantized RGB in $[0,1]$ over draws before computing PSNR. The change from the original map is $-10\log_{10}(\bar D_m/\bar D_0)$ dB. We average LPIPS-Alex (v0.1, normalization enabled) and DISTS over the same draws. Neither metric guides selection.

We measure DISTS only for files selected at $\alpha=1$ in \cref{tab:overall,tab:fixed-strict-transfer}. The 200 Open Images, 24 Kodak and 64 CLIC crops give 2,735 distinct crop--map pairs. Replaying both draws for each pair reproduces the recorded MSE and LPIPS exactly. We apply the pretrained \texttt{DISTSNetwork} in TorchMetrics 1.9.0 to single-precision RGB in $[0,1]$.

\paragraph{Paired bootstrap.}
We average each metric over the three fits per crop. Within each dataset, we compute pointwise 95\% confidence intervals from 10,000 paired bootstrap resamples of crops. The intervals are conditional on the fitted models and decoder draws.

\subsection{Encoding time}\label{app:timing}
When we code all 27 maps, G-ECVQ takes 3.036~s per crop with Fixed and 3.034~s with ARS. Screening after ARS reduces mean latency by 63.3\% under the same execution settings (\cref{tab:encoding-time}). All rate--distortion comparisons use the full lists.

\begin{table}[H]
\centering\small
\caption{\textbf{Encoding time per crop on Open Images.} Each ECVQ run covers all five budgets.}
\label{tab:encoding-time}
\setlength{\tabcolsep}{4pt}
\renewcommand{\arraystretch}{1.13}
\begin{tabular*}{\linewidth}{@{\extracolsep{\fill}}lrrrrrr@{}}
\toprule
& \multicolumn{3}{c}{Total time (s)} & \multicolumn{2}{c}{Candidate coding} & Selection\\
\cmidrule(lr){2-4}\cmidrule(lr){5-6}\cmidrule(l){7-7}
Method & Mean & Median & 95th percentile & Mean (s) & Share (\%) & Mean (ms)\\
\midrule
VQ (CoD) & 0.013 & 0.013 & 0.015 & --- & --- & ---\\
VQ + Entropy & 0.428 & 0.424 & 0.468 & --- & --- & ---\\
\midrule
C-ECVQ (Fixed) & 3.032 & 3.027 & 3.102 & 2.940 & 97.0 & 0.637\\
G-ECVQ (Fixed) & 3.036 & 3.031 & 3.106 & 2.940 & 96.8 & 0.070\\
\midrule
C-ECVQ (ARS) & 3.034 & 3.033 & 3.098 & 2.940 & 96.9 & 0.567\\
G-ECVQ (ARS) & 1.112 & 1.097 & 1.483 & 1.013 & 91.1 & 0.029\\
\bottomrule
\end{tabular*}
\par\smallskip
\begin{minipage}{\linewidth}\small
\textbf{Note.} G-ECVQ (ARS) screens candidates before coding and encodes 8.34 maps per crop on average. The other ECVQ configurations encode all 27 maps.
\end{minipage}
\end{table}

\paragraph{Candidate screening.}
For each budget, we estimate a range of file sizes for each eligible map from its quantized symbol probabilities. We discard an edited map if its lower endpoint ranks behind the best upper endpoint under the tie rules in \cref{alg:ars}. We keep the original, encode the union of retained maps once and select by actual file size. This heuristic reproduced all 3,000 G-ECVQ (ARS) decisions from the full lists. In the Fixed timing run, a near tie changed two C-ECVQ decisions on one crop, both at the same file length as before.

\paragraph{Timing protocol.}
An RTX 3090 runs CoD and computes batched rate estimates. Five single-threaded workers on a Xeon Silver 4210 encode candidates for the same crop in parallel. C-ECVQ uses the predictor only for ARS. We sum stage times after warm-up, excluding model loading, disk I/O, verification and reconstruction. We average the three fits within each of 200 crops, charging each fit the full cost of coding the shared Fixed list. For selection, we report the median of 21 runs per list after one warm-up, timing all five budgets together.
\endgroup
\clearpage
\section{Analysis of Quantization, Adaptive Search, and Optimality Gaps}\label{app:search-test}
\begingroup
\setlength{\intextsep}{6pt}
\setlength{\abovedisplayskip}{5pt}
\setlength{\belowdisplayskip}{5pt}
\setlength{\parskip}{4pt}
\captionsetup{skip=4pt}
We compare assignment rules at the same file length on a shared list, then compare search policies at the same MSE budget across lists. Both comparisons use the paired protocol in \cref{app:evaluation}.

\subsection{Effectiveness of Generative Quantization}\label{app:selected-lengths}
For $\mathcal L_b=\{m\in\mathcal L:B_\phi(I_m)=b\}$, C-ECVQ (C), G-ECVQ (G) and the list oracle (O) choose
\begin{equation}
 m_{\mathrm{C}}\in\arg\min_{m\in\mathcal L_b}\|z-q(I_m)\|_2^2,\quad
 m_{\mathrm{G}}\in\arg\min_{m\in\mathcal L_b}\hat y_m,\quad
 m_{\mathrm{O}}\in\arg\min_{m\in\mathcal L_b}\bar D_m.
 \label{eq:matched-assignment}
\end{equation}
C-ECVQ sums the signed $\Delta Q_a$ terms in FP64. C-ECVQ and G-ECVQ break ties by edit count, then mask ID. For prescribed lengths, both lists must reach $b$ in all fits (\cref{tab:assignment}). Matching the length chosen by G-ECVQ includes every crop. We verified equal byte counts and minimum feature error for C-ECVQ in all $2(600+483)+2\times5\times600=8{,}166$ comparisons.
\begin{table}[H]
\centering\small
\caption{\textbf{G-ECVQ minus C-ECVQ at G-ECVQ's length.} Brackets give 95\% intervals. Here pp denotes percentage points.}
\label{tab:ars-matched}
\setlength{\tabcolsep}{1.6pt}
\begin{tabular*}{\linewidth}{@{\extracolsep{\fill}}rrrrr@{}}
\toprule
&\multicolumn{2}{c}{PSNR difference (dB)}&\multicolumn{2}{c}{Violation rate difference (pp)}\\
\cmidrule(lr){2-3}\cmidrule(lr){4-5}
$\alpha$ & Fixed & ARS & Fixed & ARS\\
\midrule
1.00 & $+0.0137\;[0.0043,0.0231]$ & $+0.0408\;[0.0306,0.0507]$ & $+3.00\;[-2.17,8.17]$ & $-8.50\;[-13.00,-4.00]$\\
1.02 & $+0.0075\;[-0.0018,0.0169]$ & $+0.0312\;[0.0221,0.0403]$ & $+0.17\;[-2.83,3.33]$ & $-7.33\;[-10.50,-4.33]$\\
1.05 & $+0.0003\;[-0.0074,0.0078]$ & $+0.0251\;[0.0181,0.0323]$ & $-0.17\;[-2.50,2.00]$ & $-2.83\;[-5.67,-0.17]$\\
1.10 & $-0.0009\;[-0.0066,0.0040]$ & $+0.0105\;[0.0032,0.0176]$ & $+0.33\;[-0.50,1.33]$ & $-1.00\;[-2.67,0.67]$\\
1.20 & $-0.0030\;[-0.0093,0.0028]$ & $+0.0018\;[-0.0046,0.0079]$ & $+0.00\;[0.00,0.00]$ & $+0.50\;[0.00,1.50]$\\
\bottomrule
\end{tabular*}
\end{table}
At $\alpha=1$ on ARS lists, G-ECVQ gives higher PSNR than C-ECVQ on 157 crops, the same PSNR on two and lower PSNR on 41. As $\alpha$ rises to 1.20, the methods select different maps less often (486 to 198 of 600 decisions). Mean PSNR gain on those decisions falls from 0.0503 to 0.0055~dB (\cref{tab:ars-matched}).

\paragraph{Quantization--reconstruction mismatch.}\label{app:scatter}
Saving one byte with ARS yields 488 distinct image--map pairs. Of the 477 with higher feature error at every edit (196 crops), 301 lower two-draw MSE (155 crops). For 139 of the 477 pairs the MSE change reverses sign across draws (\cref{fig:geometry}). Pairs sharing a crop are dependent.

\subsection{Adaptive Search and Budget Reliability}\label{app:risk}
At $\alpha=1$, ARS gains 0.275, 0.495 and 0.460 feasible bytes per crop over Fixed for seeds 71, 72 and 73, respectively (\cref{tab:search-rd} reports means). All three fits improve PSNR over C-ECVQ at matched ARS lengths. For seed 73, G-ECVQ gains 0.0260~dB over C-ECVQ but loses 0.0078~dB relative to the original indices.
\begin{table}[H]
\centering\small
\caption{\textbf{Five MSE budgets on Open Images.} Each row covers 600 decisions. Excess (pp) is $100[r_D-\alpha]_+$, averaged over all decisions or violations only. Rate in bpp is $8\,\mathrm{Bytes}/512^2$.}
\label{tab:search-rd}
\setlength{\tabcolsep}{1.8pt}
\begin{tabular*}{\linewidth}{@{\extracolsep{\fill}}lrrrrrrrrrr@{}}
\toprule
&&\multicolumn{4}{c}{Rate and reconstruction}&\multicolumn{2}{c}{Decisions (\%)}&\multicolumn{2}{c}{Excess (pp)}&\\
\cmidrule(lr){3-6}\cmidrule(lr){7-8}\cmidrule(lr){9-10}
List & $\alpha$ & Bytes & PSNR (dB) & $\Delta$MSE (\%) & LPIPS & Viol. & Joint & All & Viol. only & FBS (B)\\
\midrule
  & 1.00 & 110.613 & 16.4441 & $+0.103$ & 0.431676 & 38.33 & 31.50 & 1.124 & 2.931 & 0.760\\
  & 1.02 & 109.158 & 16.3928 & $+1.352$ & 0.432719 & 34.00 & 61.83 & 1.517 & 4.462 & 1.742\\
Fixed & 1.05 & 107.637 & 16.2941 & $+3.780$ & 0.436112 & 33.17 & 66.67 & 1.943 & 5.857 & 2.750\\
  & 1.10 & 105.937 & 16.1494 & $+7.493$ & 0.441376 & 26.00 & 74.00 & 2.638 & 10.146 & 4.478\\
  & 1.20 & 104.588 & 15.9846 & $+11.794$ & 0.446432 & 17.50 & 82.50 & 2.069 & 11.826 & 6.240\\
\midrule
  & 1.00 & 109.877 & 16.4613 & $-0.253$ & 0.431663 & 34.67 & 47.00 & 1.420 & 4.096 & 1.170\\
  & 1.02 & 108.570 & 16.3975 & $+1.311$ & 0.433166 & 33.67 & 64.00 & 1.856 & 5.512 & 2.030\\
ARS & 1.05 & 107.330 & 16.3158 & $+3.319$ & 0.435948 & 29.17 & 70.83 & 2.080 & 7.130 & 3.152\\
  & 1.10 & 105.583 & 16.1607 & $+7.215$ & 0.440879 & 27.50 & 72.50 & 2.569 & 9.343 & 4.643\\
  & 1.20 & 104.590 & 16.0084 & $+11.235$ & 0.445251 & 17.67 & 82.33 & 2.067 & 11.702 & 6.230\\
\bottomrule
\end{tabular*}

\end{table}
\clearpage
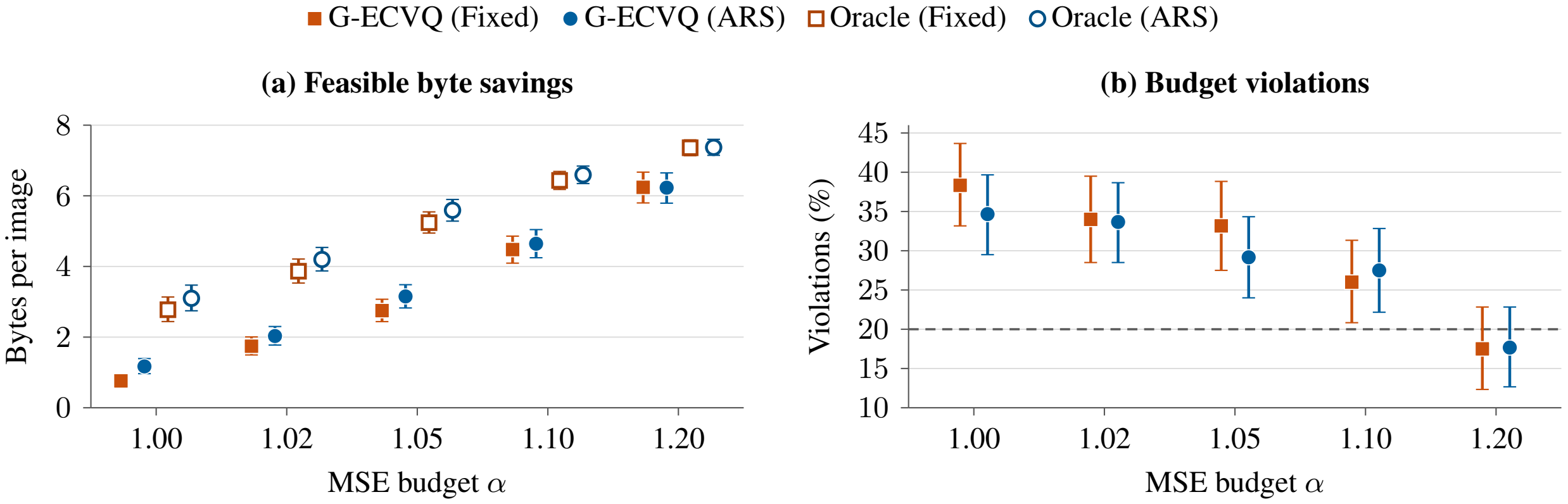
\begin{figure}[H]
\centering
\begingroup
\gecvqSearchAxes
\begin{tikzpicture}
\begin{axis}[testBudget,height=84pt,at={(0pt,0pt)},
  ymin=0,ymax=8,ytick={0,2,...,8},ylabel={Bytes per image},legend columns=4,
  legend style={at={(1.035,1.305)},anchor=south,draw=none,inner sep=0pt,
    font=\small,/tikz/every even column/.append style={column sep=5pt}}]
\addlegendimage{testFixed,only marks}\addlegendentry{G-ECVQ (Fixed)}
\addlegendimage{testArs,only marks}\addlegendentry{G-ECVQ (ARS)}
\addlegendimage{testOFixed,only marks}\addlegendentry{Oracle (Fixed)}
\addlegendimage{testOArs,only marks}\addlegendentry{Oracle (ARS)}
\addplot[testFixed,testCI] table[x expr=\thisrow{level}-.27,y=fbs,y error minus=flo,y error plus=fhi]{figures/search-fixed-data.dat};
\addplot[testArs,testCI] table[x expr=\thisrow{level}-.09,y=fbs,y error minus=flo,y error plus=fhi]{figures/search-ars-data.dat};
\addplot[testOFixed,testCI] table[x expr=\thisrow{level}+.09,y=fbs,y error minus=flo,y error plus=fhi]{figures/oracle-fixed-data.dat};
\addplot[testOArs,testCI] table[x expr=\thisrow{level}+.27,y=fbs,y error minus=flo,y error plus=fhi]{figures/oracle-ars-data.dat};
\end{axis}
\node[font=\small\bfseries] at (97pt,96pt) {(a) Feasible byte savings};
\begin{axis}[testBudget,height=84pt,at={(243pt,0pt)},
  ymin=10,ymax=46,ytick={10,15,...,45},ylabel={Violations (\%)}]
\draw[black!65,densely dashed,line width=.65pt] (axis cs:.50,20)--(axis cs:5.50,20);
\addplot[testFixed,testCI] table[x expr=\thisrow{level}-.105,y=risk,y error minus=elo,y error plus=ehi]{figures/search-fixed-data.dat};
\addplot[testArs,testCI] table[x expr=\thisrow{level}+.105,y=risk,y error minus=elo,y error plus=ehi]{figures/search-ars-data.dat};
\end{axis}
\node[font=\small\bfseries] at (340pt,96pt) {(b) Budget violations};
\end{tikzpicture}
\endgroup
\caption{\textbf{Savings and violations.} Bars give 95\% intervals. The dashed line marks the 20\% calibration target.}
\label{fig:budget-check}
\end{figure}
\begin{table}[H]
\centering\small
\caption{\textbf{ARS minus Fixed.} Pointwise 95\% intervals use unrounded data. Mean excess includes all decisions.}
\label{tab:search-effects}
\setlength{\tabcolsep}{2pt}
\begin{tabular*}{\linewidth}{@{\extracolsep{\fill}}rrrrr@{}}
\toprule
$\alpha$ & FBS (B) & Joint (pp) & Viol. (pp) & Mean excess (pp)\\
\midrule
1.00 & $+0.410\;[0.303,0.520]$ & $+15.50\;[11.17,20.17]$ & $-3.67\;[-8.33,0.83]$ & $+0.296\;[0.107,0.491]$\\
1.02 & $+0.288\;[0.138,0.442]$ & $+2.17\;[-2.50,6.83]$ & $-0.33\;[-4.50,4.00]$ & $+0.339\;[0.059,0.717]$\\
1.05 & $+0.402\;[0.207,0.608]$ & $+4.17\;[0.33,8.17]$ & $-4.00\;[-8.00,-0.33]$ & $+0.137\;[-0.052,0.330]$\\
1.10 & $+0.165\;[-0.003,0.343]$ & $-1.50\;[-4.00,1.17]$ & $+1.50\;[-1.17,4.00]$ & $-0.069\;[-0.375,0.236]$\\
1.20 & $-0.010\;[-0.193,0.163]$ & $-0.17\;[-2.67,2.17]$ & $+0.17\;[-2.17,2.67]$ & $-0.002\;[-0.312,0.349]$\\
\bottomrule
\end{tabular*}
\end{table}
At $\alpha=1$, ARS raises joint success by 15.50 points, yet excess per violation rises from 2.931 to 4.096 points (\cref{tab:search-rd,tab:search-effects}). At $1.20$, ARS selects a shortest file 97\% of the time, averaging 0.045 bytes above the list minimum. The 17.67\% violation rate has a 95\% interval of $[12.67\%,22.83\%]$, spanning the 20\% target (\cref{fig:budget-check}).

\subsection{Sources of Feasible Rate Savings}\label{app:fbs-breakdown}
At $\alpha=1$, ARS saves 442 more bytes than Fixed across 600 decisions. Feasible savings account for 246 of these bytes (55.7\% $[41.4\%,72.2\%]$). The other 196 come from files that exceed the budget (\cref{fig:credited-bytes}a).
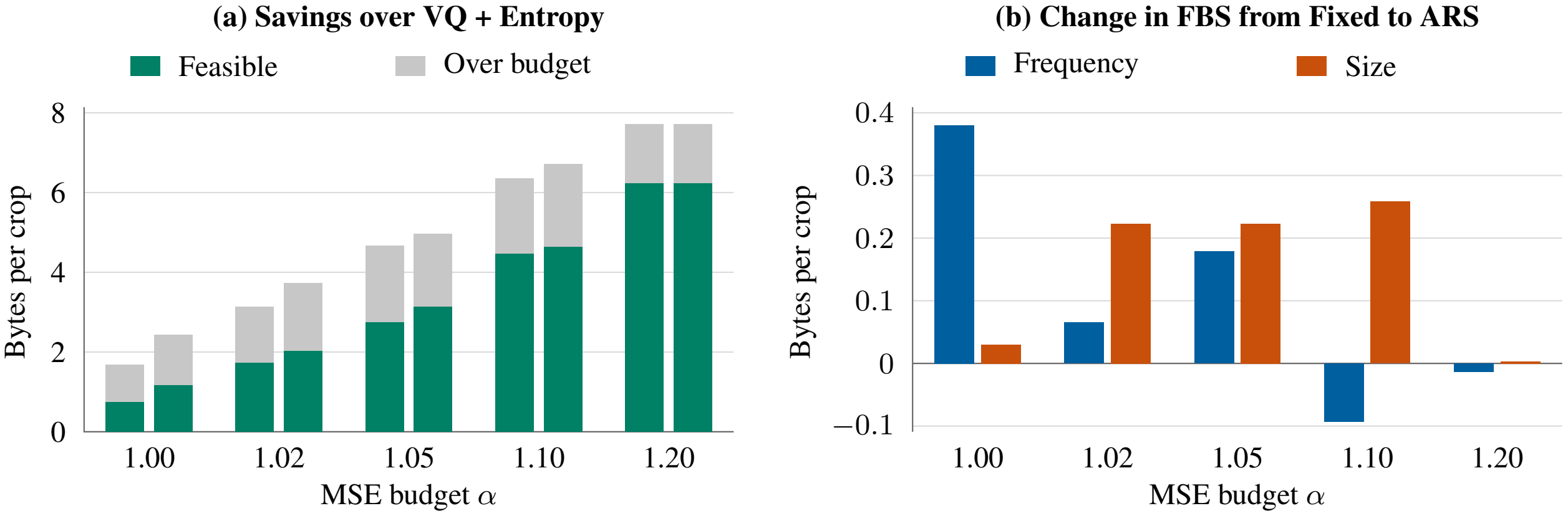
\begin{figure}[H]
\centering
\begin{tikzpicture}[x=1pt,y=0.86pt,font=\footnotesize]
\node[font=\small\bfseries] at (98,145) {(a) Savings over VQ + Entropy};
\node[font=\small\bfseries] at (348,145) {(b) Change in FBS from Fixed to ARS};
\foreach \x/\col/\txt in {14/rdGreen/Feasible,94/black!22/Over budget,266/rdBlue/Frequency,366/rdOrange/Size}{
  \fill[\col] (\x,125) rectangle ++(9,7);
  \node[anchor=west] at (\x+11,128.5) {\txt};
}
\foreach \val in {0,2,4,6,8}{
  \draw[black!14] (0,14*\val)--(196,14*\val);
  \node[anchor=east] at (-2,14*\val) {\val};
}
\draw[black!60,thin] (0,114)--(0,0)--(196,0);
\node[rotate=90,font=\small] at (-20,56) {Bytes per crop};
\foreach \i/\good/\total in {
1/0.7600000/1.6866667,
2/1.1700000/2.4233333,
3/1.7416667/3.1416667,
4/2.0300000/3.7300000,
5/2.7500000/4.6633333,
6/3.1516667/4.9700000,
7/4.4783333/6.3633333,
8/4.6433333/6.7166667,
9/6.2400000/7.7116667,
10/6.2300000/7.7100000
}{
  \pgfmathsetmacro{\xx}{19.6+39.2*floor((\i-1)/2)+7.3*(1-2*mod(\i,2))}
  \fill[rdGreen] (\xx-5.8,0) rectangle (\xx+5.8,14*\good);
  \fill[black!22] (\xx-5.8,14*\good) rectangle (\xx+5.8,14*\total);
}
\foreach \val in {-0.1,0,0.1,0.2,0.3,0.4}{
  \draw[black!14] (250,{24+220*\val})--(446,{24+220*\val});
  \node[anchor=east] at (248,{24+220*\val}) {$\val$};
}
\draw[black!60,thin] (250,114)--(250,0) (250,24)--(446,24);
\node[rotate=90,font=\small] at (217,56) {Bytes per crop};
\foreach \i/\freq/\sizeval in {
1/0.380/0.030,
2/0.065/0.223,
3/0.179/0.223,
4/-0.093/0.258,
5/-0.013/0.003
}{
  \pgfmathsetmacro{\xx}{250+39.2*(\i-.5)}
  \fill[rdBlue] (\xx-13,24) rectangle (\xx-1,{24+220*\freq});
  \fill[rdOrange] (\xx+1,24) rectangle (\xx+13,{24+220*\sizeval});
}
\foreach \i/\budget in {1/1.00,2/1.02,3/1.05,4/1.10,5/1.20}{
  \node at ({39.2*(\i-.5)},-9) {\budget};
  \node at ({250+39.2*(\i-.5)},-9) {\budget};
}
\node[font=\small] at (98,-23) {MSE budget $\alpha$};
\node[font=\small] at (348,-23) {MSE budget $\alpha$};
\end{tikzpicture}
\caption{\textbf{Savings by budget.} (a) Fixed (left) and ARS (right). (b) Frequency and size contributions to the FBS gain.}
\label{fig:credited-bytes}
\end{figure}
For joint success rate $p$ and mean bytes saved per success $s$, $\mathrm{FBS}=ps$. From Fixed (f) to ARS (a),
\[
 \mathrm{FBS}_{\mathrm a}-\mathrm{FBS}_{\mathrm f}
 =\underbrace{(p_{\mathrm a}-p_{\mathrm f})\frac{s_{\mathrm a}+s_{\mathrm f}}{2}}_{\text{frequency}}
 +\underbrace{(s_{\mathrm a}-s_{\mathrm f})\frac{p_{\mathrm a}+p_{\mathrm f}}{2}}_{\text{bytes per success}}.
\]
At $\alpha=1$, $s$ rises from 2.413 to 2.489 bytes. Frequency contributes 0.380 bytes $[0.266,0.499]$ and size 0.030 $[-0.068,0.130]$ per crop. Recomputing both terms in each bootstrap sample gives a frequency share of 92.7\% $[70.6\%,118.3\%]$ of the feasible gain. Shares can exceed 100\% when size contributes negatively. The policies succeed on different subsets.
\clearpage
\paragraph{How often shorter files meet the budget.}
Joint success is the product of the probability of shortening the file and the pass rate among shorter files (\cref{tab:joint-classes}). The same symmetric decomposition attributes 10.19 points $[7.76,12.83]$ of the 15.50-point increase to more frequent shortening and 5.31 $[1.17,9.57]$ to a higher conditional pass rate.
\begin{table}[H]
\centering\small
\caption{\textbf{Decisions at $\alpha=1$.} A pass meets the two-draw MSE budget. Only shorter files that pass contribute to FBS.}
\label{tab:joint-classes}
\setlength{\tabcolsep}{2pt}
\begin{tabular*}{\linewidth}{@{\extracolsep{\fill}}lrrrrrr@{}}
\toprule
&\multicolumn{2}{c}{Shorter file}&\multicolumn{2}{c}{Equal length}&\multicolumn{2}{c}{Rates (\%)}\\
\cmidrule(lr){2-3}\cmidrule(lr){4-5}\cmidrule(lr){6-7}
List & Pass & Fail & Pass & Fail & Shorter & Pass given shorter\\
\midrule
Fixed & 189 & 176 & 181 & 54 & 60.83 & 51.78\\
ARS & 282 & 193 & 110 & 15 & 79.17 & 59.37\\
\bottomrule
\end{tabular*}
\end{table}

\subsection{Performance Gaps to Oracle}\label{app:oracle}
The oracle uses the same two draws for selection and evaluation on each list of 27 maps, including the original. Under a budget it minimizes bytes among feasible maps, breaking ties by MSE, edit count and mask ID. At a prescribed length it minimizes measured MSE (\cref{eq:matched-assignment}).
\begin{table}[H]
\centering\small
\caption{\textbf{Budget oracle on each list.} Gap equals oracle FBS minus G-ECVQ FBS in bytes per crop, with 95\% intervals. Share is the percentage of oracle FBS attained by G-ECVQ.}
\label{tab:oracle-budget}
\setlength{\tabcolsep}{1.4pt}
\begin{tabular*}{\linewidth}{@{\extracolsep{\fill}}rrrrrrr@{}}
\toprule
&\multicolumn{3}{c}{Fixed}&\multicolumn{3}{c}{ARS}\\
\cmidrule(lr){2-4}\cmidrule(lr){5-7}
$\alpha$ & Oracle FBS (B) & Gap (B) & Share (\%) & Oracle FBS (B) & Gap (B) & Share (\%)\\
\midrule
1.00 & 2.775 & $2.015\;[1.755,2.292]$ & 27.39 & 3.098 & $1.928\;[1.682,2.187]$ & 37.76\\
1.02 & 3.865 & $2.123\;[1.920,2.330]$ & 45.06 & 4.197 & $2.167\;[1.965,2.377]$ & 48.37\\
1.05 & 5.240 & $2.490\;[2.270,2.710]$ & 52.48 & 5.592 & $2.440\;[2.220,2.660]$ & 56.36\\
1.10 & 6.435 & $1.957\;[1.713,2.198]$ & 69.59 & 6.595 & $1.952\;[1.665,2.233]$ & 70.41\\
1.20 & 7.360 & $1.120\;[0.783,1.463]$ & 84.78 & 7.372 & $1.142\;[0.808,1.497]$ & 84.51\\
\bottomrule
\end{tabular*}
\end{table}
\paragraph{Candidate availability and selection.}
At $\alpha=1$, the ARS oracle gains 0.323 feasible bytes $[0.175,0.478]$ over the Fixed oracle (\cref{tab:oracle-budget}). Both lists contain a shorter feasible file in 458 decisions, only ARS in 46, only Fixed in 34 and neither in 62. In the 458 shared cases, ARS succeeds 260 times and Fixed 186. These cases account for 221 of the 246 additional feasible bytes (89.84\% $[81.75\%,96.44\%]$). This share groups decisions by available options, whereas \cref{app:fbs-breakdown} separates success frequency from savings per success.

\paragraph{Reranking versus choosing the length.}
Of 208 ARS violations at $\alpha=1$, 143 require a longer file on the same list. Of these, 89 still allow savings and 54 require the original length. Across 600 decisions, ARS saves 702 feasible bytes. Oracle reranking at the selected length yields 797, and allowing the oracle to choose the length yields 1,859. Reranking alone closes $(797-702)/(1{,}859-702)=8.21\%$ $[5.01\%,11.92\%]$ of this FBS gap.

\paragraph{Assignment and decoder noise.}
At a prescribed length, let $P_{\mathrm{C}}$, $P_{\mathrm{G}}$ and $P_{\mathrm{O}}$ denote mean PSNR over eligible crops for the three rules in \cref{eq:matched-assignment}. The percentage of the oracle gap closed by G-ECVQ is $100(P_{\mathrm{G}}-P_{\mathrm{C}})/(P_{\mathrm{O}}-P_{\mathrm{C}})$. We recompute it in each resample (\cref{tab:oracle-noise}). For the cross-draw check X, let $m_s$ minimize MSE on draw $s$. We compute PSNR from $[D_2(m_1)+D_1(m_2)]/2$. The maps may differ, so X gives no bound for a single file.
\begin{table}[H]
\centering\small
\caption{\textbf{Assignment at prescribed lengths.} Closed measures progress from C-ECVQ to the two-draw oracle in PSNR. X selects on one draw and evaluates on the other. Brackets give 95\% intervals.}
\label{tab:oracle-noise}
\setlength{\tabcolsep}{2pt}
\begin{tabular*}{\linewidth}{@{\extracolsep{\fill}}lrrrr@{}}
\toprule
List & Saved (bytes) & Multiple maps / total & Closed (\%) & X minus G-ECVQ (dB)\\
\midrule
Fixed & 1 & 594/600 & $21.53\;[5.75,34.65]$ & $+0.0194\;[0.0108,0.0283]$\\
ARS & 1 & 537/600 & $59.42\;[49.28,68.21]$ & $+0.0084\;[0.0019,0.0153]$\\
Fixed & 3 & 474/483 & $32.21\;[9.00,48.65]$ & $+0.0167\;[0.0078,0.0261]$\\
ARS & 3 & 256/483 & $55.70\;[37.46,70.29]$ & $+0.0027\;[-0.0024,0.0082]$\\
\bottomrule
\end{tabular*}
\end{table}
At $\alpha=1$, ARS feasibility differs between draws in 151 of 600 decisions. At one byte saved on ARS lists, the oracle's lead over G-ECVQ falls from 0.026~dB on the selection draws to 0.0084~dB in the cross-draw check. At three bytes saved, only 256 of 483 ARS decisions offer a choice. The Fixed oracle then leads the ARS oracle by 0.0205~dB $[0.0065,0.0343]$.
\par\endgroup
\clearpage
\section{Pairwise Distortion Prediction and Adaptive Search}\label{app:controls}
\begingroup
\setlength{\intextsep}{5pt}
\setlength{\abovedisplayskip}{4pt}
\setlength{\belowdisplayskip}{4pt}
\setlength{\parskip}{3pt}
\captionsetup{skip=4pt}
\paragraph{Finite edits and the Gram approximation.}
For disjoint edit sets $A,B$, let $u=h_{A\cup B}-h_A-h_B$ denote the nonadditive part of the output shift. By \cref{eq:exact}, the interaction in MSE is
\begin{equation}
 \underbrace{Y_{A\cup B}-Y_A-Y_B}_{T}=\underbrace{2\langle h_A,h_B\rangle}_{H}+2\langle r+h_A+h_B,u\rangle+\|u\|^2.
 \label{eq:cross-finite}
\end{equation}
If $u=0$, the Gram term $H$ captures $T$ exactly (\cref{prop:finite}). On 200 training crops, $A$ contains the first $j$ edits and $B$ the next one ($j=1,\ldots,7$) or eight ($j=8,16,24$). We average over two shared draws. Replacing zero by $H$ raises MAE ($100|\bar T|/\bar D_0$ versus $100|\bar T-\bar H|/\bar D_0$) from 0.302 to 0.460 percentage points (pp) for one addition and from 1.604 to 2.500 pp for eight. We use $H$ only for this diagnostic.

\paragraph{Learned pair costs.}
Joint Pairs targets $100\bar T/\bar D_0$ by adding $\tfrac12 m^\top Wm$ to \cref{eq:split-score}. For grid positions $p_i$, normalized codeword changes $s_i$ and normalized quantization residuals $t_i$, we set $W_{ii}=0$ and, for $i\ne j$,
\[
 f_{ij}=\big(1,s_i^\top s_j,t_i^\top t_j,(s_i^\top t_j+s_j^\top t_i)/2\big),\qquad
 W_{ij}=\beta^\top[f_{ij},e^{-\|p_i-p_j\|_2/2}f_{ij}].
\]
For an addition, removal or swap, the marginal cost depends on the active edits through $Wm$,
\[
  \hat y_{m+\Delta m}-\hat y_m=(d+Wm)^\top\Delta m+\tfrac12\Delta m^\top W\Delta m .
\]
Ridge regression on 2,715 disjoint-set contrasts initializes $\beta$ (penalty 0.01 by five-fold cross-validation on training crops). In the final 32 updates we fit $d$ and $\beta$ jointly, adding the per-crop mean of $\ell((\varepsilon_{A\cup B}-\varepsilon_A-\varepsilon_B)/\sqrt{|A||B|})$ to \cref{eq:edits-loss}. The additive terms cancel in this contrast.

\paragraph{Development protocol.}
Each policy scores 27 maps per crop and fit (64 crops, three fits). In each of eight folds we calibrate on the other 56 crops, allowing at most 11 violations on draw 2025. We use 10,000 paired crop resamples with fixed margins and no multiplicity correction.

\paragraph{Fixed lists.}
Variants in \cref{tab:split-ablation} share 96 initial updates, optimizer state and 32 final minibatches per fit. Restoring Variant 4's singleton loss adds 0.161 feasible bytes $[0.052,0.292]$. Joint Pairs minus Additive gives $-0.069$ pp $[-0.142,0.008]$ for list MAE on draw 2025 and $-0.073$ bytes $[-0.188,0.042]$ for FBS at $\alpha=1$ using both draws.
\begin{table}[H]
\centering\small
\caption{\textbf{Predictor and search on draw 2026} ($\alpha=1$, 192 decisions per row). Changes refer to \mbox{VQ + Entropy}. Row E uses the edit costs $d$ from row D, sets $W=0$ before search and recalibrates the margin.}
\label{tab:ars-strict}
\setlength{\tabcolsep}{3pt}
\begin{tabular*}{\linewidth}{@{\extracolsep{\fill}}llrrrrrrr@{}}
\toprule
ID & Predictor + search & Edits & Bytes & $\Delta$PSNR (dB) & $\Delta$MSE (\%) & Viol. (\%) & Joint (\%) & FBS (B)\\
\midrule
A & Additive + Fixed & 4.06 & 112.302 & $+0.0212$ & $-0.448$ & 22.92 & 41.15 & 0.953\\
B & Additive + ARS & 7.06 & 111.427 & $+0.0626$ & $-1.352$ & 23.44 & 55.73 & 1.484\\
\addlinespace[2pt]
C & Joint Pairs + Fixed & 4.26 & 112.234 & $+0.0111$ & $-0.217$ & 28.65 & 34.38 & 0.833\\
D & Joint Pairs + ARS & 7.32 & 111.307 & $+0.0578$ & $-1.252$ & 26.56 & 55.21 & 1.521\\
\midrule
E & Joint Pairs (off) + ARS & 8.74 & 111.078 & $+0.0210$ & $-0.360$ & 25.00 & 42.19 & 1.500\\
\bottomrule
\end{tabular*}
\end{table}
\begin{figure}[H]
\centering
\begin{tikzpicture}[x=1pt,y=1pt,font=\footnotesize]
\begin{scope}[xshift=0pt]
\node[font=\small\bfseries] at (-6,88) {(a) Predictors under ARS, $\mathrm D-\mathrm B$};
\foreach \z in {-0.6,-0.3,0,0.3,0.6}{
  \draw[black!14] ({148*\z},2)--({148*\z},77);
  \node at ({148*\z},-6) {$\z$};
}
\draw[black!60,dashed] (0,2)--(0,77);
\node at (-109,88) {$\alpha$};
\foreach \a/\est/\low/\high [count=\j] in {
1.00/0.036/-0.130/0.208,
1.02/0.234/0.005/0.479,
1.05/-0.094/-0.427/0.203,
1.10/0.161/-0.120/0.458,
1.20/0.021/-0.094/0.135
}{
  \pgfmathsetmacro{\yy}{85-15*\j}
  \node at (-109,\yy) {\a};
  \draw[rdBlue,line width=1.05pt] ({148*\low},\yy)--({148*\high},\yy);
  \draw[rdBlue,line width=.8pt] ({148*\low},\yy-2.6)--({148*\low},\yy+2.6)
                          ({148*\high},\yy-2.6)--({148*\high},\yy+2.6);
  \fill[rdBlue] ({148*\est},\yy) circle (2.35pt);
}
\end{scope}
\begin{scope}[xshift=240pt]
\node[font=\small\bfseries] at (-6,88) {(b) Search gains, $(\mathrm D-\mathrm C)-(\mathrm B-\mathrm A)$};
\foreach \z in {-0.6,-0.3,0,0.3,0.6}{
  \draw[black!14] ({148*\z},2)--({148*\z},77);
  \node at ({148*\z},-6) {$\z$};
}
\draw[black!60,dashed] (0,2)--(0,77);
\node at (-109,88) {$\alpha$};
\foreach \a/\est/\low/\high [count=\j] in {
1.00/0.156/-0.057/0.365,
1.02/0.339/0.089/0.604,
1.05/-0.224/-0.542/0.063,
1.10/0.219/-0.078/0.516,
1.20/0.036/-0.021/0.135
}{
  \pgfmathsetmacro{\yy}{85-15*\j}
  \node at (-109,\yy) {\a};
  \draw[rdGreen,line width=1.05pt] ({148*\low},\yy)--({148*\high},\yy);
  \draw[rdGreen,line width=.8pt] ({148*\low},\yy-2.6)--({148*\low},\yy+2.6)
                          ({148*\high},\yy-2.6)--({148*\high},\yy+2.6);
  \fill[rdGreen] ({148*\est},\yy) circle (2.35pt);
}
\end{scope}
\end{tikzpicture}
\caption{\textbf{Paired FBS differences on draw 2026} (bytes per crop, pointwise 95\% intervals). Letters refer to rows of \cref{tab:ars-strict}. Positive values favor Joint Pairs in (a) FBS under ARS and (b) the FBS gain from switching to ARS. We use unrounded means.}
\label{fig:pair-effects}
\end{figure}
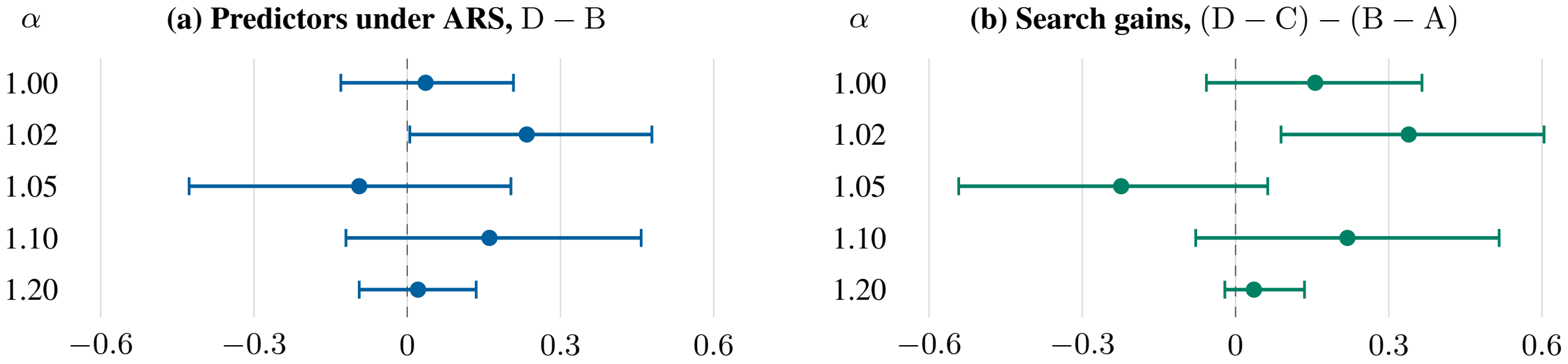
In \cref{tab:ars-strict}, ARS raises FBS by 0.531 bytes $[0.281,0.786]$ with Additive and 0.688 $[0.411,0.979]$ with Joint Pairs. Rows D and E differ in 153 of 192 candidate sets and 100 final selections. Their FBS difference (D minus E) is $+0.021$ bytes $[-0.229,0.245]$. Only at $\alpha=1.02$ do both intervals in \cref{fig:pair-effects} exclude zero. Without a consistent gain from pair terms across budgets, we retain Additive with ARS.
\par\endgroup

\clearpage
\section{Transfer to Kodak and CLIC 2020}\label{app:transfer}
\begingroup
\setlength{\intextsep}{6pt}
\setlength{\parskip}{4pt}
\captionsetup{skip=4pt}
\subsection{Assignment and Search Without Refitting}
We keep the entropy model, three predictor fits and budget margins from Open Images fixed. Each image contributes one $512\times512$ RGB center crop without resizing. All crops support 32 compatible actions and receive equal weight within each dataset.

For crop $i$ in filename order, starting at zero, all methods share noise seeds $s+2i$ and $s+2i+1$, with $s=29\,000\,000$ for Kodak and $s=29\,100\,000$ for CLIC. We average fits within crops and use the paired bootstrap in \cref{app:evaluation}. Prescribed savings require both lists to reach the exact length in all three fits.
\begin{table}[H]
\centering\small
\caption{\textbf{Search and assignment gains without refitting.} FBS compares ARS with Fixed at $\alpha=1$. PSNR compares G-ECVQ with C-ECVQ on the same ARS lists. Each $n$ counts eligible crops. Brackets give paired 95\% intervals.}
\label{tab:transfer}
\setlength{\tabcolsep}{2pt}
\begin{tabular*}{\linewidth}{@{\extracolsep{\fill}}lrcrcrc@{}}
\toprule
&\multicolumn{2}{c}{MSE budget $\alpha=1$}&\multicolumn{2}{c}{One byte saved}&\multicolumn{2}{c}{Three bytes saved}\\
\cmidrule(lr){2-3}\cmidrule(lr){4-5}\cmidrule(lr){6-7}
Dataset & $n$ & $\Delta$FBS (B) & $n$ & $\Delta$PSNR (dB) & $n$ & $\Delta$PSNR (dB)\\
\midrule
Kodak & 24 & $+0.667\;[0.347,0.986]$ & 24 & $+0.0352\;[0.0044,0.0641]$ & 18 & $+0.0042\;[-0.0231,0.0263]$\\
CLIC 2020 & 428 & $+0.540\;[0.427,0.656]$ & 428 & $+0.0373\;[0.0304,0.0446]$ & 325 & $+0.0207\;[0.0156,0.0261]$\\
\bottomrule
\end{tabular*}
\end{table}

\paragraph{Assignment at matched lengths.}
At one byte below \mbox{VQ + Entropy}, G-ECVQ improves mean PSNR over C-ECVQ on both datasets (\cref{tab:transfer}). At three bytes saved, the interval for the PSNR gain on Kodak spans zero. On CLIC, G-ECVQ gains 0.0207~dB over C-ECVQ but loses 0.0389~dB $[0.0199,0.0583]$ relative to the original indices. All four intervals for LPIPS differences span zero.

Matching C-ECVQ to the lengths chosen by ARS at $\alpha=1$ includes every crop. G-ECVQ gains 0.0405~dB $[0.0164,0.0663]$ on Kodak and 0.0451~dB $[0.0386,0.0520]$ on CLIC.
\begin{table}[H]
\centering\small
\caption{\textbf{G-ECVQ across five MSE budgets.} Viol.\ and Joint give the budget violation and joint success rates.}
\label{tab:transfer-rd}
\setlength{\tabcolsep}{1.2pt}
\renewcommand{\arraystretch}{1.10}
\begin{tabular*}{\linewidth}{@{\extracolsep{\fill}}cc*{6}{c}@{\hspace{9pt}}*{6}{c}@{}}
\toprule
\multirow{3}{*}[-2pt]{Dataset} & \multirow{3}{*}[-2pt]{$\alpha$} & \multicolumn{6}{c}{Fixed} & \multicolumn{6}{c}{ARS}\\
\cmidrule(lr){3-8}\cmidrule(lr){9-14}
& & Size & PSNR & LPIPS & Viol. & Joint & FBS & Size & PSNR & LPIPS & Viol. & Joint & FBS\\
& & (B)\,$\downarrow$ & (dB)\,$\uparrow$ & $\downarrow$ & (\%)\,$\downarrow$ & (\%)\,$\uparrow$ & (B)\,$\uparrow$
& (B)\,$\downarrow$ & (dB)\,$\uparrow$ & $\downarrow$ & (\%)\,$\downarrow$ & (\%)\,$\uparrow$ & (B)\,$\uparrow$\\
\midrule
\multirow{5}{*}{\shortstack{Kodak\\[2pt]($n=24$)}} & 1.00 & 115.625 & 16.300 & 0.43512 & 40.28 & 33.33 & 0.792 & 114.806 & 16.323 & 0.43401 & 29.17 & 58.33 & 1.458\\
 & 1.02 & 114.333 & 16.242 & 0.43483 & 41.67 & 56.94 & 1.667 & 113.764 & 16.283 & 0.43617 & 29.17 & 69.44 & 2.167\\
 & 1.05 & 112.875 & 16.172 & 0.43708 & 30.56 & 69.44 & 2.806 & 112.444 & 16.200 & 0.43813 & 25.00 & 75.00 & 3.389\\
 & 1.10 & 111.361 & 16.065 & 0.44039 & 25.00 & 75.00 & 4.333 & 110.903 & 16.033 & 0.44170 & 33.33 & 66.67 & 4.181\\
 & 1.20 & 109.903 & 15.916 & 0.44470 & 12.50 & 87.50 & 6.639 & 109.917 & 15.915 & 0.44504 & 13.89 & 86.11 & 6.514\\
\midrule
\multirow{5}{*}{\shortstack{CLIC 2020\\[2pt]($n=428$)}} & 1.00 & 110.755 & 16.868 & 0.41730 & 34.97 & 37.46 & 0.952 & 109.897 & 16.891 & 0.41749 & 33.33 & 52.41 & 1.492\\
 & 1.02 & 109.371 & 16.822 & 0.41873 & 29.60 & 64.80 & 1.945 & 108.579 & 16.836 & 0.41907 & 30.37 & 68.07 & 2.484\\
 & 1.05 & 107.783 & 16.734 & 0.42111 & 29.44 & 70.33 & 3.133 & 107.336 & 16.761 & 0.42158 & 27.57 & 72.43 & 3.522\\
 & 1.10 & 106.002 & 16.591 & 0.42602 & 27.49 & 72.51 & 4.593 & 105.573 & 16.596 & 0.42666 & 28.04 & 71.96 & 4.889\\
 & 1.20 & 104.549 & 16.424 & 0.43144 & 17.29 & 82.71 & 6.568 & 104.558 & 16.459 & 0.43074 & 16.36 & 83.64 & 6.646\\
\bottomrule
\end{tabular*}
\par\smallskip
\begin{minipage}{\linewidth}\small
\textbf{Note.} Results cover all 24 Kodak images and all 428 CLIC 2020 images (250 professional, 178 mobile). \mbox{VQ + Entropy} averages 117.542 and 112.617 bytes per crop, respectively.
\end{minipage}
\end{table}

\paragraph{Search at the original MSE target.}
At $\alpha=1$, ARS saves 2.736 bytes per Kodak crop and 2.720 per CLIC crop over \mbox{VQ + Entropy}. Counting only savings that meet the budget gives 1.458 and 1.492 bytes, respectively (\cref{tab:transfer-rd}). Switching from Fixed to ARS raises joint successes from 24 to 42 of 72 decisions on Kodak and from 481 to 673 of 1,284 on CLIC. Higher success frequency accounts for 91.4\% and 74.5\% of the respective FBS gains (\cref{app:fbs-breakdown}). On CLIC, savings per success also rise from 2.541 to 2.847 bytes. ARS gains 0.520 feasible bytes $[0.381,0.661]$ on professional images and 0.569 $[0.382,0.764]$ on mobile images.

\paragraph{Relaxed budgets.}
The paired 95\% interval for the FBS gain of ARS over Fixed stays above zero through $\alpha=1.05$ on Kodak ($+0.583$ bytes $[0.069,1.139]$) and $1.10$ on CLIC ($+0.296$ bytes $[0.162,0.429]$). At $1.20$, the differences are $-0.125$ $[-0.681,0.319]$ and $+0.078$ $[-0.049,0.210]$ bytes. Only at this budget do both ARS violation rates fall below 20\%. The Kodak interval $[1.39\%,29.17\%]$ includes the target, while the CLIC interval $[13.16\%,19.78\%]$ lies below it.

\clearpage
\subsection{Oracle Gaps on Matched Crops}
We decode every map on both lists using the same crops and noise draws. \Cref{tab:fixed-strict-transfer} reports Fixed results for the same crops as the ARS comparison in \cref{tab:overall}.
\begin{table}[H]
\centering\small
\caption{\textbf{Fixed lists at $\alpha=1$.} Bold marks the better mean of C-ECVQ and G-ECVQ at equal file lengths. The oracle selects the shortest feasible file.}
\label{tab:fixed-strict-transfer}
\setlength{\tabcolsep}{3pt}
\begin{tabular*}{\linewidth}{@{\extracolsep{\fill}}clccccccc@{}}
\toprule
\multirow{3}{*}[-2pt]{Dataset} & \multirow{3}{*}[-2pt]{Method} & Rate & \multicolumn{3}{c}{Reconstruction Quality} & \multicolumn{3}{c@{}}{Budget Performance}\\
\cmidrule(lr){3-3}\cmidrule(lr){4-6}\cmidrule(lr){7-9}
& & Bytes & PSNR & LPIPS & DISTS & Viol. & Joint & FBS\\
& & $\downarrow$ & (dB)\,$\uparrow$ & $\downarrow$ & $\downarrow$ & (\%)\,$\downarrow$ & (\%)\,$\uparrow$ & (B)\,$\uparrow$\\
\midrule
\multirow{3}{*}[-2pt]{\shortstack{Open Images\\[2pt]($n=200$)}} & \emph{Oracle} & 109.525 & 16.521 & 0.43064 & 0.199862 & 0.00 & 82.00 & 2.775\\
 & C-ECVQ & 110.613 & 16.430 & 0.43187 & 0.200498 & \textbf{35.33} & 25.50 & 0.683\\
 & \textbf{G-ECVQ} & 110.613 & \textbf{16.444} & \textbf{0.43168} & \textbf{0.200495} & 38.33 & \textbf{31.50} & \textbf{0.760}\\
\midrule
\multirow{3}{*}[-2pt]{\shortstack{Kodak\\[2pt]($n=24$)}} & \emph{Oracle} & 114.583 & 16.389 & 0.43250 & 0.185657 & 0.00 & 87.50 & 2.958\\
 & C-ECVQ & 115.625 & 16.280 & \textbf{0.43511} & 0.187185 & 44.44 & 25.00 & 0.653\\
 & \textbf{G-ECVQ} & 115.625 & \textbf{16.300} & 0.43512 & \textbf{0.186715} & \textbf{40.28} & \textbf{33.33} & \textbf{0.792}\\
\midrule
\multirow{3}{*}[-2pt]{\shortstack{CLIC 2020\\[2pt]($n=64$)}} & \emph{Oracle} & 110.656 & 17.062 & 0.42669 & 0.207769 & 0.00 & 84.38 & 2.969\\
 & C-ECVQ & 112.339 & 16.983 & 0.42619 & 0.207752 & \textbf{29.17}  & 22.92 & 0.443\\
 & \textbf{G-ECVQ} & 112.339 & \textbf{17.003} & \textbf{0.42587} & \textbf{0.207700} & \textbf{29.17} & \textbf{29.69} & \textbf{0.542}\\
\bottomrule
\end{tabular*}
\par\smallskip
\begin{minipage}{\linewidth}\small
\textbf{Note.} The transfer results here and in \cref{fig:transfer-oracle-rd} cover all 24 Kodak images and 64 of the 428 CLIC 2020 images. We selected the CLIC subset (38 professional, 26 mobile) by filename hash before reconstruction.
\end{minipage}
\end{table}
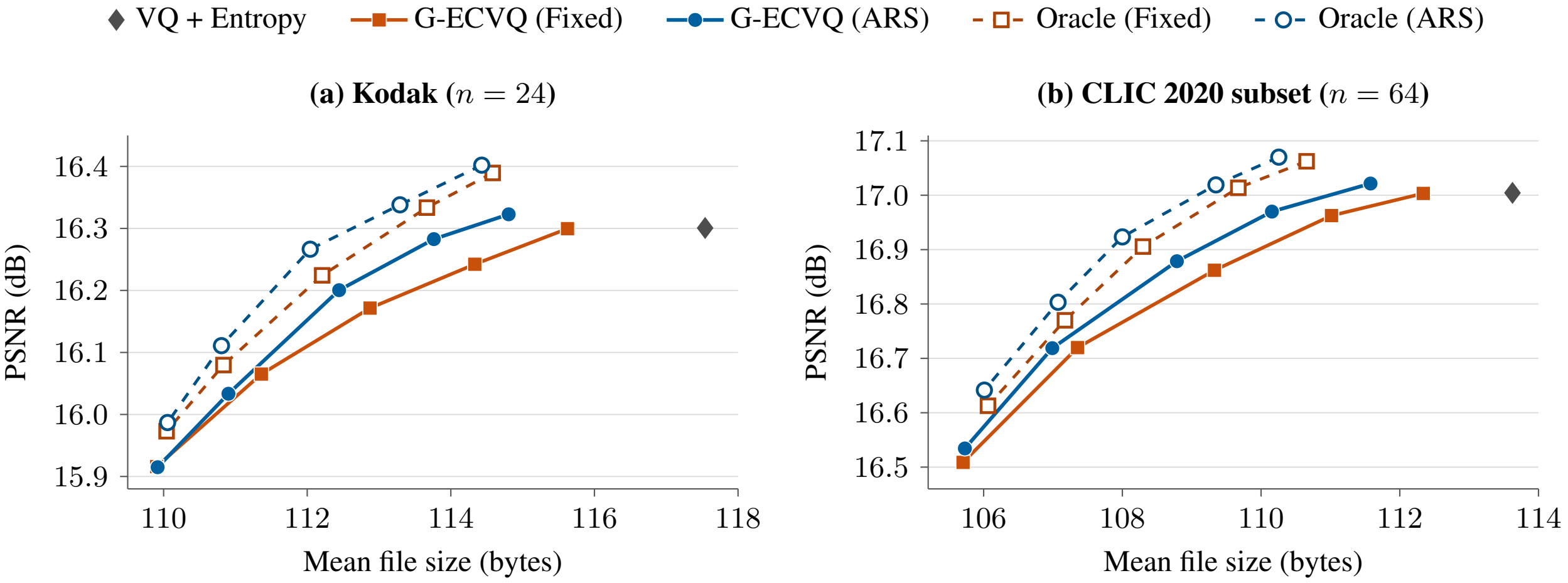
\begin{figure}[H]
\centering
\begingroup
\gecvqSearchAxes
\begin{tikzpicture}
\begin{axis}[testAxis,width=183pt,height=106pt,xlabel={Mean file size (bytes)},ylabel={PSNR (dB)},at={(0pt,0pt)},xmin=109.5,xmax=118,xtick={110,112,114,116,118},ymin=15.88,ymax=16.45,ytick={15.9,16.0,...,16.4},
   yticklabel style={/pgf/number format/fixed,/pgf/number format/fixed zerofill,/pgf/number format/precision=1},
   xticklabel style={/pgf/number format/1000 sep={}},
   legend style={at={(1.100,1.27)},anchor=south,draw=none,legend columns=5,inner sep=0pt,
   font=\small,nodes={inner xsep=1.5pt},
   /tikz/every even column/.append style={column sep=11pt}}]
  \addlegendimage{testEntropy}\addlegendentry{\hspace{2pt}VQ + Entropy}
  \addlegendimage{testFixed}\addlegendentry{G-ECVQ (Fixed)}
  \addlegendimage{testArs}\addlegendentry{G-ECVQ (ARS)}
  \addlegendimage{testOFixed}\addlegendentry{Oracle (Fixed)}
  \addlegendimage{testOArs}\addlegendentry{Oracle (ARS)}
  \addplot[testEntropy,forget plot] coordinates {(117.541667,16.3007004)};
  \addplot[testFixed,forget plot] coordinates {(115.625000,16.2996268) (114.333333,16.2422437) (112.875000,16.1715572) (111.361111,16.0651208) (109.902778,15.9159214)};
  \addplot[testOFixed,forget plot] coordinates {(114.583333,16.3894778) (113.666667,16.3335715) (112.208333,16.2243201) (110.833333,16.0796761) (110.041667,15.9729052)};
  \addplot[testArs,forget plot] coordinates {(114.805556,16.3227811) (113.763889,16.2827568) (112.444444,16.2004359) (110.902778,16.0334025) (109.916667,15.9149271)};
  \addplot[testOArs,forget plot] coordinates {(114.430556,16.4020463) (113.291667,16.3381017) (112.041667,16.2664924) (110.805556,16.1109381) (110.055556,15.9869543)};
\end{axis}
\begin{axis}[testAxis,width=183pt,height=106pt,xlabel={Mean file size (bytes)},ylabel={PSNR (dB)},at={(240pt,0pt)},xmin=105.2,xmax=114,xtick={106,108,110,112,114},ymin=16.46,ymax=17.11,ytick={16.5,16.6,...,17.1},
   yticklabel style={/pgf/number format/fixed,/pgf/number format/fixed zerofill,/pgf/number format/precision=1},
   xticklabel style={/pgf/number format/1000 sep={}}]
  \addplot[testEntropy] coordinates {(113.625000,17.0043150)};
  \addplot[testFixed] coordinates {(112.338542,17.0033336) (111.015625,16.9625764) (109.328125,16.8620261) (107.354167,16.7197952) (105.703125,16.5087028)};
  \addplot[testOFixed] coordinates {(110.656250,17.0624312) (109.671875,17.0136395) (108.296875,16.9056015) (107.171875,16.7699371) (106.062500,16.6128500)};
  \addplot[testArs] coordinates {(111.578125,17.0215110) (110.156250,16.9699229) (108.786458,16.8786698) (106.989583,16.7187887) (105.729167,16.5343235)};
  \addplot[testOArs] coordinates {(110.255208,17.0700535) (109.348958,17.0190498) (108.000000,16.9233751) (107.072917,16.8031565) (106.010417,16.6415923)};
\end{axis}
\node[font=\small\bfseries] at (91.5pt,118pt) {(a) Kodak ($n=24$)};
\node[font=\small\bfseries] at (331.5pt,118pt) {(b) CLIC 2020 subset ($n=64$)};
\end{tikzpicture}
\endgroup
\caption{\textbf{Rate--distortion curves for G-ECVQ and its list oracles on Kodak and CLIC 2020.} On both Fixed and ARS lists, G-ECVQ (solid) uses predicted MSE and the oracle (dashed) uses measured MSE. Diamonds mark \mbox{VQ + Entropy}. From right to left, $\alpha$ increases from 1.00 to 1.20.}
\label{fig:transfer-oracle-rd}
\end{figure}

\paragraph{File length selection.}
At $\alpha=1$, ARS gains 0.422 feasible bytes $[0.188,0.677]$ over Fixed on the CLIC subset. Reranking by MSE at the chosen ARS length raises FBS from 1.458 to 1.556 bytes on Kodak and from 0.964 to 1.115 on the CLIC subset. Letting the oracle choose the length as well yields 3.111 and 3.370 bytes. Reranking alone closes 5.88\% $[1.09\%,11.96\%]$ and 6.28\% $[2.82\%,11.00\%]$ of the respective FBS gaps (\cref{app:oracle}).

At $\alpha=1.20$, both policies produce shorter files on average than their list oracles (\cref{fig:transfer-oracle-rd}). A policy can beat the oracle on file size only by exceeding the measured MSE budget.

\paragraph{Assignment at prescribed lengths.}
At one byte saved, G-ECVQ closes 57.48\% $[9.2\%,84.1\%]$ of the PSNR gap from C-ECVQ to the ARS oracle on Kodak and 55.52\% $[38.4\%,67.4\%]$ on the CLIC subset (\cref{tab:assignment}). At three bytes saved on Kodak, the interval widens to $[-115.4\%,68.7\%]$. Only 18 crops qualify and the gap is just 0.030~dB.

\paragraph{Sensitivity to decoder noise.}
At one byte saved, the ARS oracle leads G-ECVQ by 0.0260~dB on Kodak and 0.0295~dB on the CLIC subset. Selecting on one draw and evaluating on the other (\cref{app:oracle}) reduces these leads to 0.0003~dB $[-0.0193,0.0229]$ and 0.0109~dB $[0.0023,0.0199]$, respectively.
\par\endgroup

\clearpage
\section{Visual comparison across datasets}\label{app:visual}
\begingroup
\setlength{\intextsep}{3pt}
% Use the original PNGs for both views. All coordinates refer to the 512 x 512 crop.
\def\gecvqTileWidth{95}
\def\gecvqCropW{176}
\def\gecvqCropH{138}
\pgfmathsetmacro{\gecvqZoomW}{\gecvqTileWidth/\gecvqCropW*512}
\pgfmathsetmacro{\gecvqZoomH}{\gecvqTileWidth*\gecvqCropH/\gecvqCropW}
\pgfmathsetmacro{\gecvqStep}{(487.6-\gecvqTileWidth)/4}
\begin{figure}[H]
\centering
\begin{tikzpicture}[x=1pt,y=-1pt,inner sep=0pt,outer sep=0pt]
\foreach \col/\method in {0/{Reference},1/{VQ / VQ + Entropy},2/{List oracle},3/{C-ECVQ},4/{G-ECVQ}}{
  \node[font=\small\bfseries] at ({\col*\gecvqStep+.5*\gecvqTileWidth},5) {\method};
}
\draw[black!65,line width=.5pt] (0,12.5)--(487.6,12.5);
% openimages  d979bd9ba400a20c  fit 71  draw 28000044  (top-left coordinates in pixels)
  \begin{scope}[shift={(0,{17+193.5*0})}]
    \begin{scope}[shift={({0*\gecvqStep},0)}]
      \node[anchor=north west] at (0,0) {\includegraphics[width=\gecvqTileWidth pt]{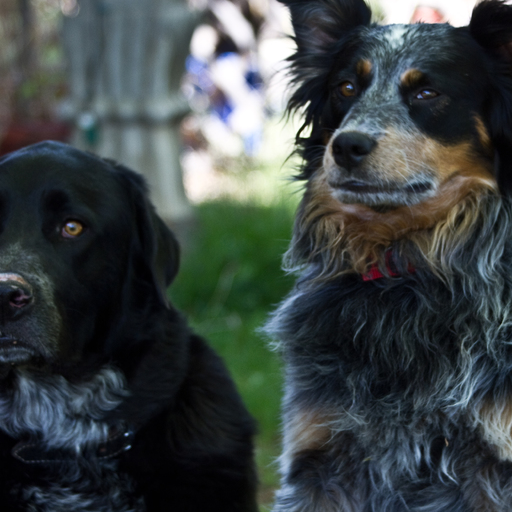}};
      \draw[white,line width=1.35pt] ({303/512*\gecvqTileWidth},{38/512*\gecvqTileWidth})
        rectangle ++({\gecvqCropW/512*\gecvqTileWidth},{\gecvqCropH/512*\gecvqTileWidth});
      \draw[rdOrange,line width=.7pt] ({303/512*\gecvqTileWidth},{38/512*\gecvqTileWidth})
        rectangle ++({\gecvqCropW/512*\gecvqTileWidth},{\gecvqCropH/512*\gecvqTileWidth});
      \begin{scope}[shift={(0,{\gecvqTileWidth+2})}]
        \clip (0,0) rectangle (\gecvqTileWidth,\gecvqZoomH);
        \node[anchor=north west] at ({-303/512*\gecvqZoomW},{-38/512*\gecvqZoomW})
          {\includegraphics[width=\gecvqZoomW pt]{figures/openimages-ref.png}};
      \end{scope}
      \node[font=\footnotesize,text height=6pt,text depth=1.5pt] at ({.5*\gecvqTileWidth},{\gecvqTileWidth+\gecvqZoomH+9.5}) {\textbf{(a) Open Images}};
    \end{scope}
    \begin{scope}[shift={({1*\gecvqStep},0)}]
      \node[anchor=north west] at (0,0) {\includegraphics[width=\gecvqTileWidth pt]{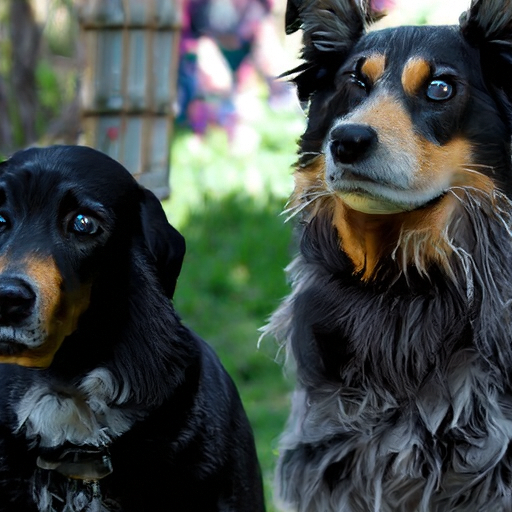}};
      \draw[white,line width=1.35pt] ({303/512*\gecvqTileWidth},{38/512*\gecvqTileWidth})
        rectangle ++({\gecvqCropW/512*\gecvqTileWidth},{\gecvqCropH/512*\gecvqTileWidth});
      \draw[rdOrange,line width=.7pt] ({303/512*\gecvqTileWidth},{38/512*\gecvqTileWidth})
        rectangle ++({\gecvqCropW/512*\gecvqTileWidth},{\gecvqCropH/512*\gecvqTileWidth});
      \begin{scope}[shift={(0,{\gecvqTileWidth+2})}]
        \clip (0,0) rectangle (\gecvqTileWidth,\gecvqZoomH);
        \node[anchor=north west] at ({-303/512*\gecvqZoomW},{-38/512*\gecvqZoomW})
          {\includegraphics[width=\gecvqZoomW pt]{figures/openimages-cod.png}};
      \end{scope}
      \node[font=\footnotesize,text height=6pt,text depth=1.5pt] at ({.5*\gecvqTileWidth},{\gecvqTileWidth+\gecvqZoomH+9.5}) {132 / 115\,B\enspace$\cdot$\enspace16.24\,dB};
    \end{scope}
    \begin{scope}[shift={({2*\gecvqStep},0)}]
      \node[anchor=north west] at (0,0) {\includegraphics[width=\gecvqTileWidth pt]{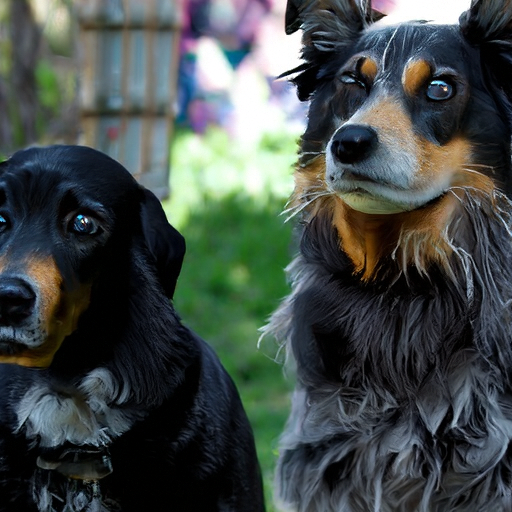}};
      \draw[white,line width=1.35pt] ({303/512*\gecvqTileWidth},{38/512*\gecvqTileWidth})
        rectangle ++({\gecvqCropW/512*\gecvqTileWidth},{\gecvqCropH/512*\gecvqTileWidth});
      \draw[rdOrange,line width=.7pt] ({303/512*\gecvqTileWidth},{38/512*\gecvqTileWidth})
        rectangle ++({\gecvqCropW/512*\gecvqTileWidth},{\gecvqCropH/512*\gecvqTileWidth});
      \begin{scope}[shift={(0,{\gecvqTileWidth+2})}]
        \clip (0,0) rectangle (\gecvqTileWidth,\gecvqZoomH);
        \node[anchor=north west] at ({-303/512*\gecvqZoomW},{-38/512*\gecvqZoomW})
          {\includegraphics[width=\gecvqZoomW pt]{figures/openimages-oracle.png}};
      \end{scope}
      \node[font=\footnotesize,text height=6pt,text depth=1.5pt] at ({.5*\gecvqTileWidth},{\gecvqTileWidth+\gecvqZoomH+9.5}) {113\,B\enspace$\cdot$\enspace16.31\,dB};
    \end{scope}
    \begin{scope}[shift={({3*\gecvqStep},0)}]
      \node[anchor=north west] at (0,0) {\includegraphics[width=\gecvqTileWidth pt]{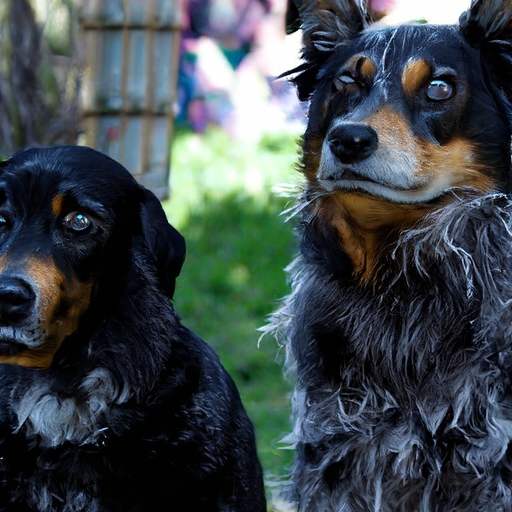}};
      \draw[white,line width=1.35pt] ({303/512*\gecvqTileWidth},{38/512*\gecvqTileWidth})
        rectangle ++({\gecvqCropW/512*\gecvqTileWidth},{\gecvqCropH/512*\gecvqTileWidth});
      \draw[rdOrange,line width=.7pt] ({303/512*\gecvqTileWidth},{38/512*\gecvqTileWidth})
        rectangle ++({\gecvqCropW/512*\gecvqTileWidth},{\gecvqCropH/512*\gecvqTileWidth});
      \begin{scope}[shift={(0,{\gecvqTileWidth+2})}]
        \clip (0,0) rectangle (\gecvqTileWidth,\gecvqZoomH);
        \node[anchor=north west] at ({-303/512*\gecvqZoomW},{-38/512*\gecvqZoomW})
          {\includegraphics[width=\gecvqZoomW pt]{figures/openimages-c.png}};
      \end{scope}
      \node[font=\footnotesize,text height=6pt,text depth=1.5pt] at ({.5*\gecvqTileWidth},{\gecvqTileWidth+\gecvqZoomH+9.5}) {106\,B\enspace$\cdot$\enspace15.98\,dB};
    \end{scope}
    \begin{scope}[shift={({4*\gecvqStep},0)}]
      \node[anchor=north west] at (0,0) {\includegraphics[width=\gecvqTileWidth pt]{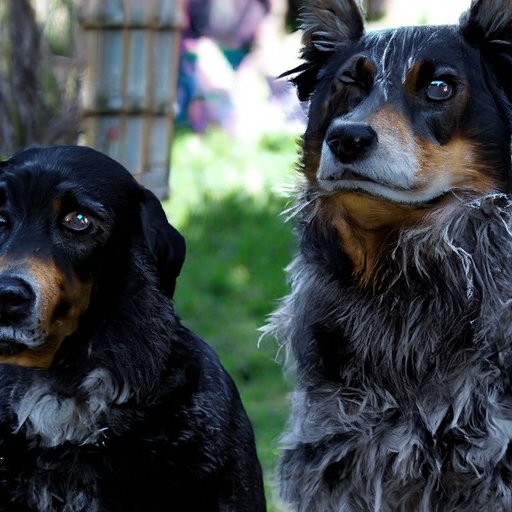}};
      \draw[white,line width=1.35pt] ({303/512*\gecvqTileWidth},{38/512*\gecvqTileWidth})
        rectangle ++({\gecvqCropW/512*\gecvqTileWidth},{\gecvqCropH/512*\gecvqTileWidth});
      \draw[rdOrange,line width=.7pt] ({303/512*\gecvqTileWidth},{38/512*\gecvqTileWidth})
        rectangle ++({\gecvqCropW/512*\gecvqTileWidth},{\gecvqCropH/512*\gecvqTileWidth});
      \begin{scope}[shift={(0,{\gecvqTileWidth+2})}]
        \clip (0,0) rectangle (\gecvqTileWidth,\gecvqZoomH);
        \node[anchor=north west] at ({-303/512*\gecvqZoomW},{-38/512*\gecvqZoomW})
          {\includegraphics[width=\gecvqZoomW pt]{figures/openimages-g.png}};
      \end{scope}
      \node[font=\footnotesize,text height=6pt,text depth=1.5pt] at ({.5*\gecvqTileWidth},{\gecvqTileWidth+\gecvqZoomH+9.5}) {106\,B\enspace$\cdot$\enspace16.29\,dB};
    \end{scope}
  \end{scope}
% kodak  kodim22  fit 71  draw 29000042  (top-left coordinates in pixels)
  \begin{scope}[shift={(0,{17+193.5*1})}]
    \begin{scope}[shift={({0*\gecvqStep},0)}]
      \node[anchor=north west] at (0,0) {\includegraphics[width=\gecvqTileWidth pt]{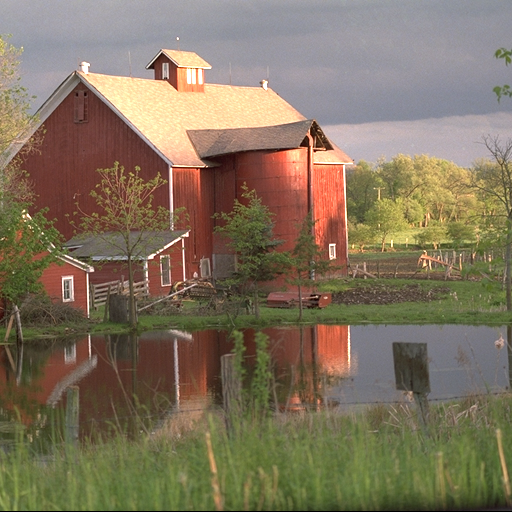}};
      \draw[white,line width=1.35pt] ({322/512*\gecvqTileWidth},{294/512*\gecvqTileWidth})
        rectangle ++({\gecvqCropW/512*\gecvqTileWidth},{\gecvqCropH/512*\gecvqTileWidth});
      \draw[rdOrange,line width=.7pt] ({322/512*\gecvqTileWidth},{294/512*\gecvqTileWidth})
        rectangle ++({\gecvqCropW/512*\gecvqTileWidth},{\gecvqCropH/512*\gecvqTileWidth});
      \begin{scope}[shift={(0,{\gecvqTileWidth+2})}]
        \clip (0,0) rectangle (\gecvqTileWidth,\gecvqZoomH);
        \node[anchor=north west] at ({-322/512*\gecvqZoomW},{-294/512*\gecvqZoomW})
          {\includegraphics[width=\gecvqZoomW pt]{figures/kodak-ref.png}};
      \end{scope}
      \node[font=\footnotesize,text height=6pt,text depth=1.5pt] at ({.5*\gecvqTileWidth},{\gecvqTileWidth+\gecvqZoomH+9.5}) {\textbf{(b) Kodak 22}};
    \end{scope}
    \begin{scope}[shift={({1*\gecvqStep},0)}]
      \node[anchor=north west] at (0,0) {\includegraphics[width=\gecvqTileWidth pt]{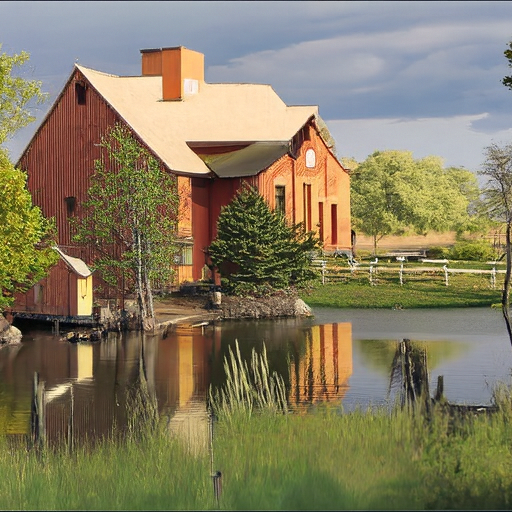}};
      \draw[white,line width=1.35pt] ({322/512*\gecvqTileWidth},{294/512*\gecvqTileWidth})
        rectangle ++({\gecvqCropW/512*\gecvqTileWidth},{\gecvqCropH/512*\gecvqTileWidth});
      \draw[rdOrange,line width=.7pt] ({322/512*\gecvqTileWidth},{294/512*\gecvqTileWidth})
        rectangle ++({\gecvqCropW/512*\gecvqTileWidth},{\gecvqCropH/512*\gecvqTileWidth});
      \begin{scope}[shift={(0,{\gecvqTileWidth+2})}]
        \clip (0,0) rectangle (\gecvqTileWidth,\gecvqZoomH);
        \node[anchor=north west] at ({-322/512*\gecvqZoomW},{-294/512*\gecvqZoomW})
          {\includegraphics[width=\gecvqZoomW pt]{figures/kodak-cod.png}};
      \end{scope}
      \node[font=\footnotesize,text height=6pt,text depth=1.5pt] at ({.5*\gecvqTileWidth},{\gecvqTileWidth+\gecvqZoomH+9.5}) {132 / 125\,B\enspace$\cdot$\enspace16.51\,dB};
    \end{scope}
    \begin{scope}[shift={({2*\gecvqStep},0)}]
      \node[anchor=north west] at (0,0) {\includegraphics[width=\gecvqTileWidth pt]{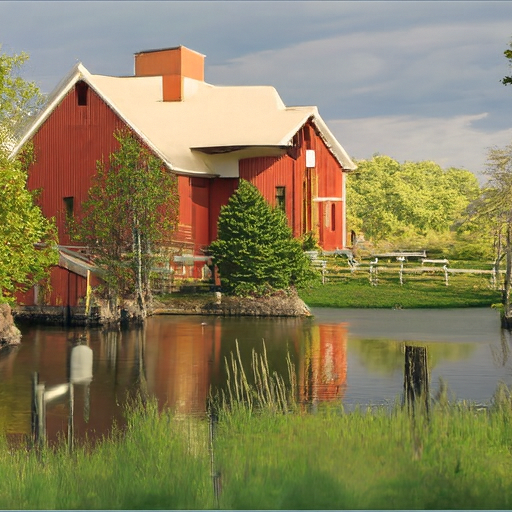}};
      \draw[white,line width=1.35pt] ({322/512*\gecvqTileWidth},{294/512*\gecvqTileWidth})
        rectangle ++({\gecvqCropW/512*\gecvqTileWidth},{\gecvqCropH/512*\gecvqTileWidth});
      \draw[rdOrange,line width=.7pt] ({322/512*\gecvqTileWidth},{294/512*\gecvqTileWidth})
        rectangle ++({\gecvqCropW/512*\gecvqTileWidth},{\gecvqCropH/512*\gecvqTileWidth});
      \begin{scope}[shift={(0,{\gecvqTileWidth+2})}]
        \clip (0,0) rectangle (\gecvqTileWidth,\gecvqZoomH);
        \node[anchor=north west] at ({-322/512*\gecvqZoomW},{-294/512*\gecvqZoomW})
          {\includegraphics[width=\gecvqZoomW pt]{figures/kodak-oracle.png}};
      \end{scope}
      \node[font=\footnotesize,text height=6pt,text depth=1.5pt] at ({.5*\gecvqTileWidth},{\gecvqTileWidth+\gecvqZoomH+9.5}) {118\,B\enspace$\cdot$\enspace16.98\,dB};
    \end{scope}
    \begin{scope}[shift={({3*\gecvqStep},0)}]
      \node[anchor=north west] at (0,0) {\includegraphics[width=\gecvqTileWidth pt]{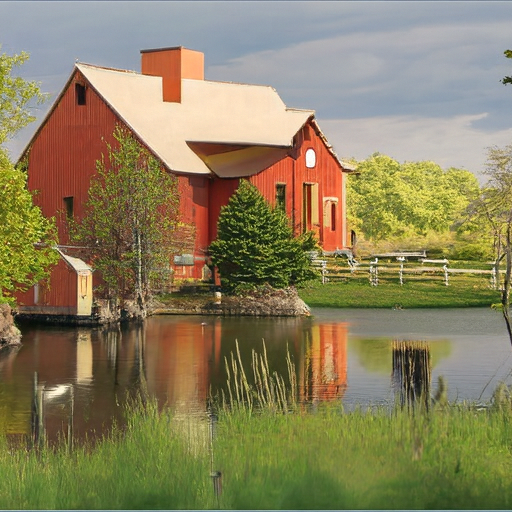}};
      \draw[white,line width=1.35pt] ({322/512*\gecvqTileWidth},{294/512*\gecvqTileWidth})
        rectangle ++({\gecvqCropW/512*\gecvqTileWidth},{\gecvqCropH/512*\gecvqTileWidth});
      \draw[rdOrange,line width=.7pt] ({322/512*\gecvqTileWidth},{294/512*\gecvqTileWidth})
        rectangle ++({\gecvqCropW/512*\gecvqTileWidth},{\gecvqCropH/512*\gecvqTileWidth});
      \begin{scope}[shift={(0,{\gecvqTileWidth+2})}]
        \clip (0,0) rectangle (\gecvqTileWidth,\gecvqZoomH);
        \node[anchor=north west] at ({-322/512*\gecvqZoomW},{-294/512*\gecvqZoomW})
          {\includegraphics[width=\gecvqZoomW pt]{figures/kodak-c.png}};
      \end{scope}
      \node[font=\footnotesize,text height=6pt,text depth=1.5pt] at ({.5*\gecvqTileWidth},{\gecvqTileWidth+\gecvqZoomH+9.5}) {119\,B\enspace$\cdot$\enspace16.75\,dB};
    \end{scope}
    \begin{scope}[shift={({4*\gecvqStep},0)}]
      \node[anchor=north west] at (0,0) {\includegraphics[width=\gecvqTileWidth pt]{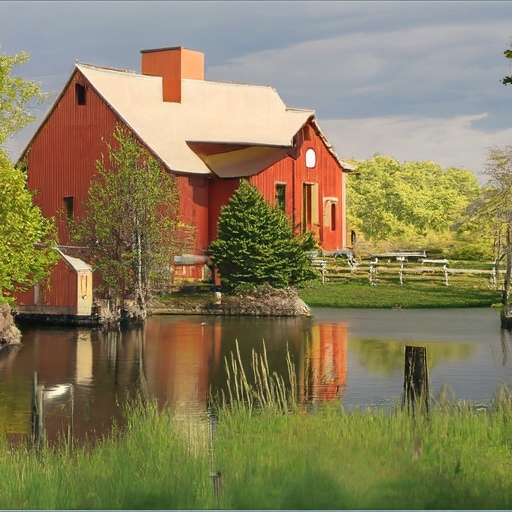}};
      \draw[white,line width=1.35pt] ({322/512*\gecvqTileWidth},{294/512*\gecvqTileWidth})
        rectangle ++({\gecvqCropW/512*\gecvqTileWidth},{\gecvqCropH/512*\gecvqTileWidth});
      \draw[rdOrange,line width=.7pt] ({322/512*\gecvqTileWidth},{294/512*\gecvqTileWidth})
        rectangle ++({\gecvqCropW/512*\gecvqTileWidth},{\gecvqCropH/512*\gecvqTileWidth});
      \begin{scope}[shift={(0,{\gecvqTileWidth+2})}]
        \clip (0,0) rectangle (\gecvqTileWidth,\gecvqZoomH);
        \node[anchor=north west] at ({-322/512*\gecvqZoomW},{-294/512*\gecvqZoomW})
          {\includegraphics[width=\gecvqZoomW pt]{figures/kodak-g.png}};
      \end{scope}
      \node[font=\footnotesize,text height=6pt,text depth=1.5pt] at ({.5*\gecvqTileWidth},{\gecvqTileWidth+\gecvqZoomH+9.5}) {119\,B\enspace$\cdot$\enspace16.88\,dB};
    \end{scope}
  \end{scope}
% clic2020  f5bd415c8855b11d15c48bc2c238ce79  fit 71  draw 29100832  (top-left coordinates in pixels)
  \begin{scope}[shift={(0,{17+193.5*2})}]
    \begin{scope}[shift={({0*\gecvqStep},0)}]
      \node[anchor=north west] at (0,0) {\includegraphics[width=\gecvqTileWidth pt]{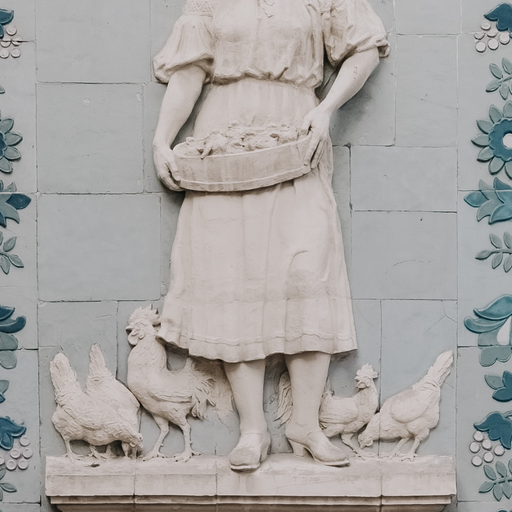}};
      \draw[white,line width=1.35pt] ({196/512*\gecvqTileWidth},{339/512*\gecvqTileWidth})
        rectangle ++({\gecvqCropW/512*\gecvqTileWidth},{\gecvqCropH/512*\gecvqTileWidth});
      \draw[rdOrange,line width=.7pt] ({196/512*\gecvqTileWidth},{339/512*\gecvqTileWidth})
        rectangle ++({\gecvqCropW/512*\gecvqTileWidth},{\gecvqCropH/512*\gecvqTileWidth});
      \begin{scope}[shift={(0,{\gecvqTileWidth+2})}]
        \clip (0,0) rectangle (\gecvqTileWidth,\gecvqZoomH);
        \node[anchor=north west] at ({-196/512*\gecvqZoomW},{-339/512*\gecvqZoomW})
          {\includegraphics[width=\gecvqZoomW pt]{figures/clic2020-ref.png}};
      \end{scope}
      \node[font=\footnotesize,text height=6pt,text depth=1.5pt] at ({.5*\gecvqTileWidth},{\gecvqTileWidth+\gecvqZoomH+9.5}) {\textbf{(c) CLIC 2020}};
    \end{scope}
    \begin{scope}[shift={({1*\gecvqStep},0)}]
      \node[anchor=north west] at (0,0) {\includegraphics[width=\gecvqTileWidth pt]{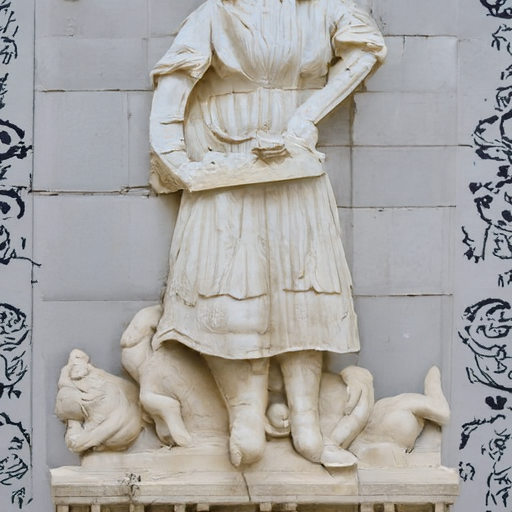}};
      \draw[white,line width=1.35pt] ({196/512*\gecvqTileWidth},{339/512*\gecvqTileWidth})
        rectangle ++({\gecvqCropW/512*\gecvqTileWidth},{\gecvqCropH/512*\gecvqTileWidth});
      \draw[rdOrange,line width=.7pt] ({196/512*\gecvqTileWidth},{339/512*\gecvqTileWidth})
        rectangle ++({\gecvqCropW/512*\gecvqTileWidth},{\gecvqCropH/512*\gecvqTileWidth});
      \begin{scope}[shift={(0,{\gecvqTileWidth+2})}]
        \clip (0,0) rectangle (\gecvqTileWidth,\gecvqZoomH);
        \node[anchor=north west] at ({-196/512*\gecvqZoomW},{-339/512*\gecvqZoomW})
          {\includegraphics[width=\gecvqZoomW pt]{figures/clic2020-cod.png}};
      \end{scope}
      \node[font=\footnotesize,text height=6pt,text depth=1.5pt] at ({.5*\gecvqTileWidth},{\gecvqTileWidth+\gecvqZoomH+9.5}) {132 / 124\,B\enspace$\cdot$\enspace17.21\,dB};
    \end{scope}
    \begin{scope}[shift={({2*\gecvqStep},0)}]
      \node[anchor=north west] at (0,0) {\includegraphics[width=\gecvqTileWidth pt]{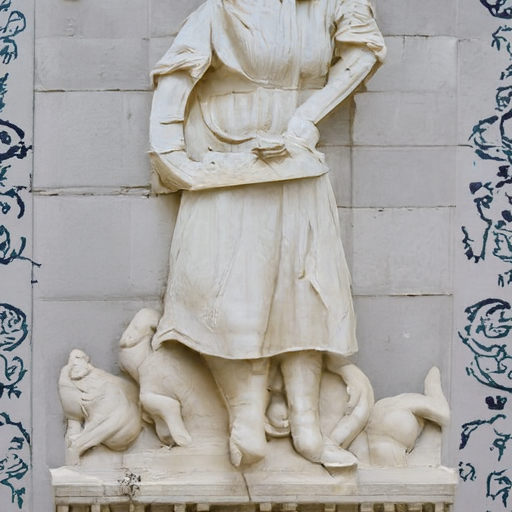}};
      \draw[white,line width=1.35pt] ({196/512*\gecvqTileWidth},{339/512*\gecvqTileWidth})
        rectangle ++({\gecvqCropW/512*\gecvqTileWidth},{\gecvqCropH/512*\gecvqTileWidth});
      \draw[rdOrange,line width=.7pt] ({196/512*\gecvqTileWidth},{339/512*\gecvqTileWidth})
        rectangle ++({\gecvqCropW/512*\gecvqTileWidth},{\gecvqCropH/512*\gecvqTileWidth});
      \begin{scope}[shift={(0,{\gecvqTileWidth+2})}]
        \clip (0,0) rectangle (\gecvqTileWidth,\gecvqZoomH);
        \node[anchor=north west] at ({-196/512*\gecvqZoomW},{-339/512*\gecvqZoomW})
          {\includegraphics[width=\gecvqZoomW pt]{figures/clic2020-oracle.png}};
      \end{scope}
      \node[font=\footnotesize,text height=6pt,text depth=1.5pt] at ({.5*\gecvqTileWidth},{\gecvqTileWidth+\gecvqZoomH+9.5}) {121\,B\enspace$\cdot$\enspace17.40\,dB};
    \end{scope}
    \begin{scope}[shift={({3*\gecvqStep},0)}]
      \node[anchor=north west] at (0,0) {\includegraphics[width=\gecvqTileWidth pt]{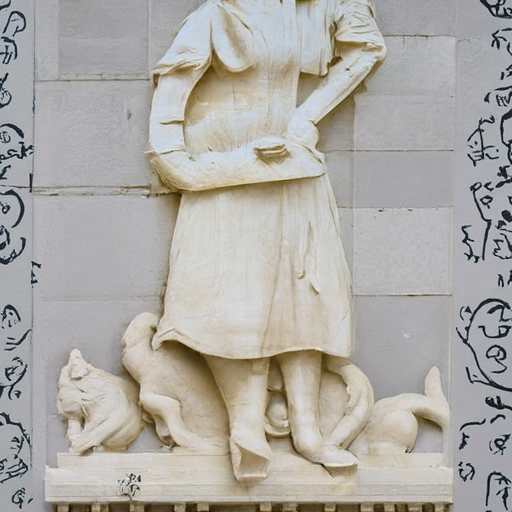}};
      \draw[white,line width=1.35pt] ({196/512*\gecvqTileWidth},{339/512*\gecvqTileWidth})
        rectangle ++({\gecvqCropW/512*\gecvqTileWidth},{\gecvqCropH/512*\gecvqTileWidth});
      \draw[rdOrange,line width=.7pt] ({196/512*\gecvqTileWidth},{339/512*\gecvqTileWidth})
        rectangle ++({\gecvqCropW/512*\gecvqTileWidth},{\gecvqCropH/512*\gecvqTileWidth});
      \begin{scope}[shift={(0,{\gecvqTileWidth+2})}]
        \clip (0,0) rectangle (\gecvqTileWidth,\gecvqZoomH);
        \node[anchor=north west] at ({-196/512*\gecvqZoomW},{-339/512*\gecvqZoomW})
          {\includegraphics[width=\gecvqZoomW pt]{figures/clic2020-c.png}};
      \end{scope}
      \node[font=\footnotesize,text height=6pt,text depth=1.5pt] at ({.5*\gecvqTileWidth},{\gecvqTileWidth+\gecvqZoomH+9.5}) {117\,B\enspace$\cdot$\enspace17.01\,dB};
    \end{scope}
    \begin{scope}[shift={({4*\gecvqStep},0)}]
      \node[anchor=north west] at (0,0) {\includegraphics[width=\gecvqTileWidth pt]{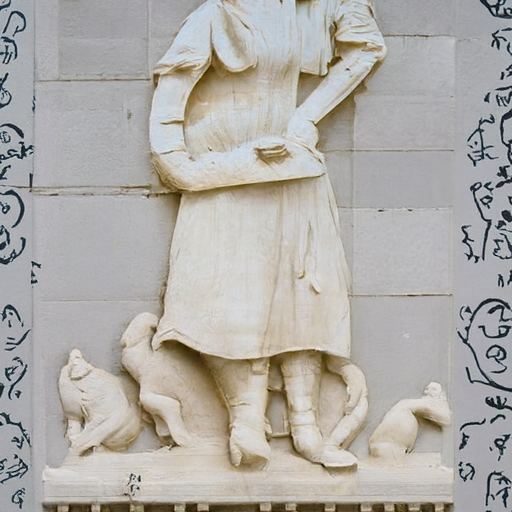}};
      \draw[white,line width=1.35pt] ({196/512*\gecvqTileWidth},{339/512*\gecvqTileWidth})
        rectangle ++({\gecvqCropW/512*\gecvqTileWidth},{\gecvqCropH/512*\gecvqTileWidth});
      \draw[rdOrange,line width=.7pt] ({196/512*\gecvqTileWidth},{339/512*\gecvqTileWidth})
        rectangle ++({\gecvqCropW/512*\gecvqTileWidth},{\gecvqCropH/512*\gecvqTileWidth});
      \begin{scope}[shift={(0,{\gecvqTileWidth+2})}]
        \clip (0,0) rectangle (\gecvqTileWidth,\gecvqZoomH);
        \node[anchor=north west] at ({-196/512*\gecvqZoomW},{-339/512*\gecvqZoomW})
          {\includegraphics[width=\gecvqZoomW pt]{figures/clic2020-g.png}};
      \end{scope}
      \node[font=\footnotesize,text height=6pt,text depth=1.5pt] at ({.5*\gecvqTileWidth},{\gecvqTileWidth+\gecvqZoomH+9.5}) {117\,B\enspace$\cdot$\enspace16.90\,dB};
    \end{scope}
  \end{scope}
\end{tikzpicture}
\caption{\textbf{Selected reconstructions at $\alpha=1$ with ARS.} Each row gives file sizes and full-crop PSNR for the first shared noise draw (fit 71). VQ (CoD) and VQ + Entropy decode identically. The oracle minimizes bytes under the two-draw MSE budget. At equal length, G-ECVQ has higher PSNR than C-ECVQ in (a) and (b) and lower PSNR in (c) on this draw.}
\label{fig:assignment-examples}
\end{figure}
\endgroup

\end{document}